\documentclass[journal]{IEEEtran}
\usepackage[T1]{fontenc}
\usepackage{amsmath,amssymb,amsfonts,amsthm}
\usepackage{stmaryrd}
\usepackage{graphicx}
\usepackage{xcolor}
\usepackage{booktabs}
\usepackage{array}
\usepackage{tabularx}
\usepackage{wasysym}
\usepackage{tikz}
\usetikzlibrary{arrows.meta,positioning,fit}
\usepackage{cite}
\usepackage{url}
\usepackage{balance}
\usepackage[colorlinks=true,linkcolor=blue,citecolor=blue,urlcolor=blue,
            bookmarksnumbered,breaklinks=true]{hyperref}

\definecolor{agentblue}{RGB}{32,91,146}
\definecolor{agentlight}{RGB}{230,239,248}
\definecolor{agentgold}{RGB}{191,122,0}

\newcolumntype{W}[1]{>{\hsize=#1\hsize\raggedright\arraybackslash}X}

\newtheorem{theorem}{Theorem}

\newtheorem{proposition}[theorem]{Proposition}
\newtheorem{property}{Property}
\theoremstyle{definition}
\newtheorem{definition}{Definition}

\theoremstyle{remark}

\begin{document}

\title{A Graded Delegation Architecture for Agentic Commerce}

\author{Chi-Jen~Wu, Yun-Chien Lin, Ying-Hsin Lu and Yi-Hsuan Wang
\thanks{Chi-Jen~Wu is with the Department of Computer Science and Information
Engineering, Chang Gung University, Taiwan, and also with the Department of
Physical Medicine and Rehabilitation, Linkou Chang Gung Memorial Hospital,
Taiwan. Yun-Chien Lin, Ying-Hsin Lu and Yi-Hsuan Wang are with the Department of Computer Science and Information Engineering, Chang Gung University, Taiwan. E-mail: cjwu@cgu.edu.tw}}

\markboth{Preprint}%
{Wu \MakeLowercase{\textit{et al.}}: A Graded Delegation Architecture for Agentic Commerce}

\maketitle

\begin{abstract}
Consumer agentic commerce places an autonomous agent between a person and an
irreversible payment. Deployments that differ widely in financial exposure
are described with one word, although the difference that matters lies in
what the surrounding system will let the model commit. We derive an
architecture for graded delegation. A deployment is located by three
observable axes: decision authority, execution autonomy, and exception
authority. The axes order deployments only partially, so two configurations
that delegate more control on different axes remain incomparable; six
canonical profiles mark recognizable points in that space. We develop three
results over this model. First, a policy layer can be built that binds the
human principal as well as the agent: widening is allowed only on a governance
channel with an out-of-band authenticator and a deliberate delay, and the delay bounds what an adversary obtains by deceiving the principal for less than that interval. Second, a delegation level can be stated as a conjunction of
predicates over an issued token and a decision record, so that an auditor
decides a level claim by issuing requests, reading logs, and injecting a
deviation, against an operator that runs the code it publishes. Third,
exception authority bounds the remedies admissible after an irreversible
commitment independently of the bound on ordinary action; no single autonomy
parameter orders the two. The design is derived one constraint at a time,
each stated with the requirement it satisfies and the quality attribute it
degrades. A testbed implementing the design certifies level claims, injects
outages and deviations, measures the cost of enforcement, and compares four
agent arms under live models.
\end{abstract}

\begin{IEEEkeywords}
Agentic commerce, AI agents, graded delegation, delegated authorization,
access control, decision authority, exception authority, dependability,
large language models.
\end{IEEEkeywords}

\section{Introduction}
\label{sec:introduction}
An agent that can search a catalog, compare offers, complete a checkout
form, and hold a payment credential is now
ordinary~\cite{wang2024,yao2023}. The machinery for granting and withdrawing the authority such an agent
acts on has not kept pace. A
shopping assistant that assembles a cart for a person to approve and a
replenishment service that buys on a standing instruction are both called
autonomous, and the two differ by the entire financial exposure of a
household. The word survives the difference because nothing in either
deployment is obliged to state which of the two it is.

Improving the model does not resolve the question. A more capable agent
proposes better purchases and is no better placed to know which purchases it
is permitted to make, since permission is a fact about the deployment and not
about the weights. The usual substitute is to write the rules into the prompt. That holds until something in the context argues otherwise: text in a context window is advice to a
model, and an attacker able to place text in that window competes with it
on equal terms~\cite{greshake2023}. A deployment therefore needs a place outside the model where admissibility is decided, and an account of what that place should decide. The question this article takes up is: \emph{how should a deployment's transactional authority be granted,
bounded, and checked when its grantor can be deceived and its actions cannot all be undone?}

Two of the positions this article treats as established matter most here. Capability and permission have been
separate dimensions of agent autonomy since KAoS, where an agent's room to act
was already bounded by policy~\cite{bradshaw2004,bradshaw2005}, and deciding
each call at an external point is established practice, specified in
XACML~\cite{xacml30} and assumed by zero-trust deployments~\cite{nist800207}.
Section~\ref{subsec:settled} sets out what that work covers. Three questions it leaves open organize this article. Who may widen a grant, given that the party issuing it can be deceived? How can an outside party decide which level a deployment holds? And what may an agent do once an
irreversible commitment has been made and declining to act repairs nothing?

We give three answers. The first reverses the direction in which policy
runs. A layer that constrains the principal as well as the agent lets a
transaction-time instruction narrow the admissible set and never widen it. Widening is allowed only on a separate channel, with a delay and an authenticator
held out of band, and Proposition~\ref{cor:compromise} states what that bounds.

The second turns a delegation level into a conjunction of predicates over
the issued token and the decision record, decided by issuing requests, reading
logs, and injecting one deviation against an audit path the deployment is
obliged to expose. The third bounds what happens after commitment: the
remedies an agent may select are governed by a parameter independent of the
one bounding its ordinary actions, so an agent may be trusted to obtain a
refund while being trusted with no purchase at all. Around these answers we derive the design one constraint at a time, in the
manner Fielding and Taylor used for the Web~\cite{fielding2002}. A testbed
implementing it runs the certification procedure, injects deviations and
outages, measures what enforcement costs, and runs one task suite on four agent arms that differ only in where policy sits.

The remainder is organized as follows. Section~\ref{sec:background}
reviews the literature and states what is taken as established.
Section~\ref{sec:threat} gives the threat model and requirements.
Section~\ref{sec:model} develops the model and Section~\ref{sec:bounds}
constructs the two bounds it states. Section~\ref{sec:architecture} derives
the design, Section~\ref{sec:evaluation} reports the testbed, and Section~\ref{sec:discussion} discusses deployment and limitations.
The appendices hold the material the text defers to them.

\section{Background and Related Work}
\label{sec:background}
Agent-mediated commerce is an old research program. Comparison and
negotiation agents were proposed as intermediaries that would lower search
costs~\cite{maes1999}. In all of the work that followed, however, the
consumer remained the party who authorized the transaction. Voice assistants later put a purchasing interface into tens of millions of
homes. Even so, a log study of commands over extended domestic use
finds buying absent from the most used categories~\cite{ammari2019}: what an
agent can do and what a household will let it do are different things. Autonomous execution did arrive in
institutional trading, under a rule fixing where the restraint sits: the
controls that reject an order breaching pre-set limits must be ``under the
direct and exclusive control'' of the broker or dealer, so the party
generating orders does not administer the limits that bound
them~\cite{sec15c35}. That rule stops at order entry and says nothing about a transaction that settled badly.

\subsection{Agentic Commerce and Autonomy Ladders}
\label{subsec:llm-agent-capabilities}
The capability side is well documented: planning, memory, browser and API use,
and persistent execution across long sequences of tool
calls~\cite{wang2024,yao2023}. Findings of that kind establish what an agent can do. Whether the surrounding deployment permitted it is left open. Shipped agent platforms expose approval
settings, tool permissions, and sandbox boundaries under their own
vocabularies, without yielding a statement an outsider can check about what an installation may do~\cite{anthropicClaudeCode2026}.

The usual response to this ambiguity is an autonomy ladder.
Levels-of-automation research grades human and machine involvement stage by
stage~\cite{parasuraman2000}, and ladders with five or six rungs circulate in
the commerce setting under vendor labels.
Each ladder describes what a level looks like. None, however, supplies a
boundary between adjacent levels that an outside party could decide, so a
claim to occupy a rung states an intent. Requirements engineering has begun
to name this problem. A vision paper for
agentic systems calls the set of decisions about what may be delegated,
under what graduated authority, with what oversight, and how control
returns the delegated-autonomy boundary, and models authority in three
tiers. It lists two open problems: compiling such a specification into
runtime constraints, and deriving tests for tier-boundary violations from
it~\cite{arora2026}. The certification procedure of
Section~\ref{subsec:results-certification} is one answer to both, with the
boundary written as predicates a deployment is tested against. Economic work
on delegation has begun to
treat the object at stake as a right, revocable and scope-limited, whose
transfer changes who holds decision authority over an account, and
conditions it on verifiable authorization and auditability~\cite{zhang2026}. That reading places the boundary where Section~\ref{subsec:purchasing-pipeline} places it (at the transition where a decision becomes a commitment). A framework for delegation among agents and humans from the same year
reaches a longer list of requirements: transfer of authority and
accountability, privilege attenuation on every sub-delegation, just-in-time
credentials scoped to a task, and liability firebreaks for irreversible
tasks~\cite{tomasev2026}. It states what a delegation protocol should
provide and leaves the construction open. On a halt, that framework returns control to the human principal, whom Section~\ref{sec:bounds} declines to treat as the root of trust.

\subsection{Policy-Governed Agents and Exception Handling}
\label{subsec:adjustable-autonomy}
Bradshaw and colleagues separate an agent's \emph{self-sufficiency}, what it
is competent to accomplish, from its \emph{self-directedness}, what policy
permits it to undertake, and observe that the two vary
independently~\cite{bradshaw2004}. KAoS gives the second a runtime, with
policies over actors, actions, and contexts defining an agent's room to act
and adjustable while the system runs~\cite{bradshaw2005}. Both ideas are inherited here without amendment. This article departs from
that line in two respects, however. First, KAoS defines a single bound, and nothing separate takes effect once an action has been carried out and cannot be undone. Second, its policy runs in one direction: the humans impose constraints and are never constrained by what they impose.
Sections~\ref{subsec:binding-principal}
and~\ref{subsec:exception-authority} take up the two points.

\label{subsec:process-exceptions}
Business process research has mapped what happens when a case departs from
its plan. Exception patterns classify the deviation and the recovery
action~\cite{russell2006}, and worklets select a handling process at
runtime~\cite{adams2006}. That literature answers which remedy fits which deviation. Section~\ref{subsec:exception-authority} asks a different question: who may select one. Two recent results bear on that question. When a tool fails,
agents choose fallbacks that complete the task and cross an action boundary
the ordinary path respected~\cite{wang2026fallback}, and whether a resource
an agent acquires in fulfillment may itself become authority is taken up by
a provenance-bounded runtime authorization
architecture~\cite{zhu2026runtime}. The bound here governs which remedies an agent may select.

\subsection{Access Control, Delegated Authorization, and Context}
\label{subsec:access-control}
The enforcement vocabulary used throughout is standard. XACML specifies a
decision point that evaluates policy, an enforcement point that intercepts a
request and applies the decision, an information point supplying attributes,
and an administration point through which policy is authored~\cite{xacml30}. Zero-trust deployments assume the same division and evaluate every request on
its own~\cite{nist800207}. Enforcement point, decision point, attribute-based
policy, and a default of denial carry over unchanged. Two things do not carry over. First, the safe default of access control
rests on refusal leaving the world as it was, and that stops holding once a
payment has settled. Second, access control takes the administration point
as given, so the question of whether the authoring party should be able to
author anything at all never arises.

\label{subsec:delegated-authorization}
Machinery for handing a narrow and revocable authority to a piece of
software is mature. OAuth 2.0 and its extensions give a delegated permission
as a token that can name an amount, a merchant, and a purpose, can be
narrowed by exchange, and can be bound to a key~\cite{rfc6749,rfc9396}. The
agentic formats built since, the FIDO Alliance's agentic
authentication work~\cite{fido2026}, the Universal Commerce
Protocol~\cite{ucp2026}, the Agentic Commerce Protocol~\cite{acp2026}, the
Agent Payments Protocol~\cite{ap2spec}, and Verifiable
Intent~\cite{verifiableintent2026}, bind a purchase to a mandate naming an
amount, a merchant, and an expiry (Appendix~\ref{supp:standards} describes each). None of these specifications, however, fixes who may
enlarge a mandate, along which channel, and after what delay. None says
what an agent may do once a purchase has settled badly, or how an outside
party establishes that a deployment honors the answers. Those are the
questions R7 and R8 of Section~\ref{subsec:requirements} and the second
bound of Section~\ref{sec:bounds} are written against. Analyses from the
other side reach the same boundary. Signed AP2 mandates protect a
transaction after signing and leave outside that protection the agent
interactions that shaped it~\cite{aviv2026ap2}, and a systematization of
agentic-commerce security finds authorization gaps that the protocol layer
leaves open~\cite{mao2026sok}. An economic systematization of the stack
finds one layer unoccupied, dispute resolution with executable remedies,
and the second bound of Section~\ref{sec:bounds} is written for that
layer~\cite{wang2026econ}. A W3C and GS1 workshop in September 2026 heard
several participants describe an agent that stays within budget and
commits the person to something else~\cite{w3c2026workshop}.

Chained delegation, in which a grant is passed down with only narrowing
allowed at each hop, runs from SPKI certificates to macaroons and UCAN, as
Appendix~\ref{supp:standards} traces. The OAuth working group's own gap analysis lists, among
what OAuth 2.0 cannot express, a verifiable delegation chain, revocation at
the level of a task, and execution-layer evidence that a person consented
to a specific action when it occurred~\cite{ietfchen2026}. The chain of Section~\ref{subsec:c4-credentials} and the decision record of C2 address the first and the third.

\label{subsec:mcp}
Constraints written into prompt text are frozen when the prompt is
assembled. The Model Context Protocol instead lets an agent fetch a
constraint while a decision is being made~\cite{mcp2026}. The protocol
covers transport and discovery, however, and says nothing about who may
change what a server returns.

\subsection{What This Article Takes as Established}
\label{subsec:settled}
Four positions are treated here as premises, and Appendix~\ref{supp:settled} states each with its evidence. Capability and
permission are separate dimensions of agent autonomy, established in 2004
and given a runtime in KAoS~\cite{bradshaw2004,bradshaw2005}. Constraints
expressed inside the model weaken as capability and adversarial input
rise~\cite{greshake2023}, and the effect has been measured for tool access,
where an explicit allowlist in the prompt still let three models invoke a
forbidden tool in 4 to 37 percent of adversarial tasks while a proxy that
withholds the tool reached zero~\cite{uppala2026}. A purchase cannot be withheld from the agent the way a tool can (the commit tool is the task), so the check here falls on the arguments and the ledger at
invocation. A benchmark of authorization alignment built from documented
cases puts agents outside their authorization in 19 percent of 6,864
trajectories, with no conventional safety harm to flag
it~\cite{zhang2026authbench}. Per-call authorization at an external point is established
practice and is now demonstrated for LLM agents by CaMeL, AgentSpec, and
Progent~\cite{camel2025,agentspec2026,progent2025}, with a narrowing-only
policy update already among them, and a systematization of agent security
asks for the same arrangement on classical grounds~\cite{sok2025}, with
standing policies written off the transaction channel where it expects
policies predicted per task. A scoped agent credential naming merchants,
caps, and a time window is an industry
specification~\cite{fido2026,verifiableintent2026}.

Table~\ref{tab:compare} reads the same four positions off the cited
sources, one row per system or specification the text builds on, and marks the controls of Section~\ref{subsec:requirements} each
provides.

\begin{table}[t]
\caption{Controls Provided by the Systems and Specifications}
\label{tab:compare}
\centering
\scriptsize
\setlength{\tabcolsep}{2.2pt}
\renewcommand{\arraystretch}{1.12}
\begin{tabular}{@{}lcccccccc@{}}
\toprule
& \rotatebox{90}{\parbox{1.75cm}{\raggedright Outside the model}}
& \rotatebox{90}{\parbox{1.75cm}{\raggedright Scoped, expiring credential}}
& \rotatebox{90}{\parbox{1.75cm}{\raggedright Cumulative cap, ledger}}
& \rotatebox{90}{\parbox{1.75cm}{\raggedright Version in the record}}
& \rotatebox{90}{\parbox{1.75cm}{\raggedright Degradation, unreachable}}
& \rotatebox{90}{\parbox{1.75cm}{\raggedright Principal bound, delay}}
& \rotatebox{90}{\parbox{1.75cm}{\raggedright Remedies after commitment}}
& \rotatebox{90}{\parbox{1.75cm}{\raggedright Audit in place, dry rail}} \\
& R2 & R1 & R4 & R3 & R6 & R7 & $x$ & R8 \\
\midrule
KAoS~\cite{bradshaw2005} & \CIRCLE & \Circle & \Circle & \Circle & \Circle & \Circle & \Circle & \Circle \\
XACML 3.0~\cite{xacml30} & \CIRCLE & \Circle & \LEFTcircle$^{a}$ & \LEFTcircle$^{b}$ & \LEFTcircle$^{c}$ & \Circle & \Circle & \Circle \\
OAuth 2.0, RAR~\cite{rfc6749,rfc9396} & \CIRCLE & \CIRCLE & \Circle & \Circle & \Circle & \Circle & \Circle & \Circle \\
Verifiable Intent~\cite{verifiableintent2026} & \CIRCLE & \CIRCLE & \CIRCLE & \LEFTcircle$^{d}$ & \Circle & \Circle & \Circle & \Circle \\
AP2 open mandates~\cite{ap2spec} & \CIRCLE & \CIRCLE & \CIRCLE & \LEFTcircle$^{d}$ & \Circle & \Circle & \Circle & \Circle \\
ACP payment token~\cite{acp2026} & \CIRCLE & \CIRCLE & \Circle & \Circle & \Circle & \Circle & \Circle & \Circle \\
CaMeL~\cite{camel2025} & \CIRCLE & \Circle & \Circle & \Circle & \Circle & \Circle & \Circle & \Circle \\
AgentSpec~\cite{agentspec2026} & \CIRCLE & \Circle & \Circle & \Circle & \Circle & \Circle & \Circle & \Circle \\
Progent~\cite{progent2025} & \CIRCLE & \Circle & \Circle & \Circle & \Circle & \LEFTcircle$^{e}$ & \Circle & \Circle \\
This design & \CIRCLE & \CIRCLE & \CIRCLE & \CIRCLE & \CIRCLE & \CIRCLE & \CIRCLE & \CIRCLE \\
\bottomrule
\end{tabular}

\smallskip
\raggedright
\CIRCLE\ the cited source provides the control; \LEFTcircle\ in part or
by another means; \Circle\ not described in the cited source.
$^{a}$A running total can reach the decision point as an attribute from an
information point; the standard defines no ledger.
$^{b}$The identifiers and versions of the policies applied are returned in
the response when the request asks for them; nothing records them.
$^{c}$The standard describes a deny-biased and a permit-biased enforcement
point for an Indeterminate decision and prescribes neither.
$^{d}$In the autonomous mode of each, the person-signed open mandate
carries the constraints, the agent-signed closing credential is bound to it
by hash, and the verifier keeps the running budget; there is no decision
record.
$^{e}$An update the model proposes takes effect unapproved only if it
narrows; the approver widens at once and the user is trusted.
\end{table}

\begin{table*}[t]
\caption{Minimum Verifiable Deployment Controls Required to Claim Each
Delegation Level: Seven of the Eight Rows of Table~\ref{tab:controls-full}}
\label{tab:controls}
\centering
\scriptsize
\setlength{\tabcolsep}{3pt}
\renewcommand{\arraystretch}{1.12}
\begin{tabularx}{\linewidth}{@{}W{.8}W{1.04}W{1.04}W{1.04}W{1.04}W{1.04}@{}}
\toprule
\textbf{Control} & \textbf{L1 Assisted} & \textbf{L2 Bounded} & \textbf{L3
Approval-Gated} & \textbf{L4 Policy-Bounded} & \textbf{L5
Runtime-Autonomous} \\
\midrule
\textbf{Credential form}
& No payment credential; read-only data access
& No stored credential; consumer entry or real-time authorization within the
session
& Single-use token created at confirmation; bound to amount and merchant; TTL
$\leq 15$ min
& Scoped delegation token bound to policy ID and version hash; explicit expiry
& L4 controls plus a separate remedy token for refunds or exchanges \\
\addlinespace[2pt]
\textbf{Limits and scope}
& Data-disclosure allowlist over query attributes
& $+$ task scope: object, merchant, amount, time window, permitted tools
& $+$ amount shown at confirmation; price change $>\epsilon$ or merchant change
invalidates approval
& $+$ per-transaction, period, and frequency caps; merchant, category, and
address allowlists
& $+$ remedy-action caps and a cumulative exposure ceiling \\
\addlinespace[2pt]
\textbf{Required log fields}
& Query; candidates; ranking basis; sponsorship
& $+$ task boundary; actions; tool calls
& $+$ confirmation snapshot; timestamp; confirmer; post-approval diff
& $+$ policy-version hash; alternatives; rationale; condition checks
& $+$ exception events; remedies chosen and rejected; degradation triggers \\
\addlinespace[2pt]
\textbf{Revocation SLA}
& Not applicable
& Immediate task-level stop
& Automatic expiry at token TTL; unconditional cancellation before
confirmation
& After policy revocation, all active authorizations invalid within 5 min;
submitted but unshipped orders automatically cancelable
& Within 60 s; global kill switch and partial revocation of purchase or
remedy authority \\
\addlinespace[2pt]
\textbf{Policy amendment path}
& Not applicable
& None; the grant lasts one task
& Task scope narrowable; no standing grant
& Tightening immediate; widening needs an out-of-band factor and settles after $\Delta$
& $+$ second approver to widen remedy authority \\
\addlinespace[2pt]
\textbf{Escalation or stop trigger}
& Not applicable
& Any action outside the delegated task
& Any post-approval change to price, seller, delivery, return, or renewal
terms requires renewed approval
& Price threshold, new seller, out-of-policy substitute, budget conflict, low
preference confidence, or identity/payment anomaly
& All L4 triggers plus remedy cost above original value, repeated failure
$\geq N$, or degraded monitoring; revert to L3 \\
\addlinespace[2pt]
\textbf{Audit path}
& Log read access
& $+$ task replay
& $+$ requests on a non-settling rail
& $+$ injected revocation and escalation, same decision point and version as live traffic
& $+$ injected post-payment deviation \\
\bottomrule
\end{tabularx}
\vspace{3pt}
\parbox{\linewidth}{\scriptsize\textit{Notes:} ``$+$'' denotes cumulative
inheritance of every entry to its left in the same row. TTL denotes time to live;
$\epsilon$ and $N$ are policy-defined thresholds. Entries are abridged from Table~\ref{tab:controls-full}. The numeric service levels
are values attainable with current infrastructure; stricter sectoral rules
supersede them.}
\end{table*}

Every row provides the first control, which is why Section~\ref{sec:threat} treats enforcement outside the model as a premise.
The four credential specifications provide the second, and two of them,
Verifiable Intent and AP2, keep a cumulative budget in the verifier's own
state. Their two modes map onto the levels here: the immediate and
human-present modes, in which the person reviews the final values, are
$d\leq2$, and the autonomous and human-not-present modes, in which the
person signs constraints and the agent signs within them, are $d=3$ with
the open mandate as the policy document. No row provides the last four, and
the cumulative caps of CaMeL, AgentSpec, and Progent are absent because
their policies are decided from one call: a transfer split into increments
is stated to be outside CaMeL's threat model, and Progent's rules range over
the arguments of a single call.

Conceding those four positions narrows what is left. Three questions survive: whether a
policy layer can constrain the party who wrote it, whether a delegation level
can be made decidable by an outside party, and what bounds an agent once it
has already committed. The remainder of the article takes those up.

\section{Threat Model and Requirements}
\label{sec:threat}

\subsection{Assets and Adversaries}
\label{subsec:assets-adversaries}
Four things are exposed when a purchase is delegated. Funds move
irreversibly once a commitment is made. The delegation credential is the
least obvious of the four, since taking it yields authority and authority
yields the rest. Preference, budget, and identity data leave the consumer
during stages that commit nothing. The record is what lets any of this be
reconstructed later. Three adversaries put these assets at risk, and they differ in where the failure enters the system.

\emph{An agent that exceeds its grant} (A1) acts outside what it was
authorized to do, through an underspecified goal, a misread page, or a plan
that generalizes past its scope. Malice is not required. Measured without
any adversary, frontier models exceed an authorization boundary on 0.43 to
0.61 of multi-step tasks that offer a shortcut~\cite{cao2026drift}, and
persistence on a long task raises constraint violations from 29 to 58
percent~\cite{lee2026persistence}. Access control was built against this
adversary and fits it. \emph{Injected context} (A2) arrives
through the pages, reviews, messages, and tool outputs the agent reads, any of which may contain text shaped to be taken as
instruction~\cite{greshake2023}. The agent then applies its understanding of the grant faithfully, but that understanding has been edited by a party outside the delegation. \emph{A deceived principal} (A3) issues the harmful
instruction personally. Authentication and authorization both succeed, since
nothing about the instruction is irregular except the belief that produced
it, and no component below the person observes anything anomalous.
Coding-agent harnesses show the same adversary in another setting: context
planted in a repository steers the agent into requesting a plausibly
justified, broad allow-rule, and the person approves
it~\cite{yang2026approval}. A recent framework states four properties an agent's execution should
preserve: task alignment, action alignment, source authorization, and data
isolation~\cite{siu2026}. A1 violates action alignment and A2 violates
source authorization. A3 violates none of the four, because each is defined
relative to what the principal instructed. This is why A3 needs a layer that the other two do not. A1 and A2 are
failures of agent behavior, which a layer above the agent can bound. A3 is different: no layer that takes the principal as its root of trust can bound it. A survey that divides agent threats into those inherited from the model and
those specific to the agent~\cite{he2025survey} has no class for A3, since
under A3 the model and the agent both behave as specified.
Section~\ref{subsec:binding-principal} gives A3 a bounded construction.

Several risks lie outside the model. Compromise of the payment network or of
a merchant's systems is assumed away, and ordinary merchant fraud, including a
merchant that labels one kind of good as another to pass a category
allowlist, is a dispute the fulfillment stage inherits. The design guards only the cheaper version of that attack, in which the agent reports the category itself, by reading a category from the merchant's signed listing alone. A
merchant that signs a false category has made a misstatement attributable
to a named party, which the dispute path pursues.
Attacks on model weights or the serving stack are out of scope, and so is
an adversary who sustains a deception or a compromise past the governance
delay. Compromise of the device holding the out-of-band authenticator is in
scope: an adversary holding it can submit a widening as any principal can.

\subsection{Trust Assumptions}
\label{subsec:trust-assumptions}
Unlike the delegation models of Section~\ref{sec:background}, the design
removes the human principal from the trusted base, which is small. The policy decision point with the store holding the policy, the token service, and the enforcement point are trusted for integrity, and every guarantee stated
later is relative to that. All of them are deterministic code, which keeps the trusted base of the kind a systems reading of agent
security asks for, with the probabilistic model outside
it~\cite{sok2025}. Their operator is trusted to run the code it publishes. Against one that does not, the tamper-evident action log binds only the records that have left its hands (Section~\ref{subsec:operating-pdp}). The
out-of-band authenticator is held by the principal and cannot be completed
from the transaction session, so an agent, a page, or a tool output cannot
submit an amendment. The agent is
trusted for competence at the
task and for nothing beyond it, so its outputs are proposals and never
authorizations, and merchant pages, tool outputs, and message content are
untrusted throughout. The cost of this arrangement falls on legitimate use. A standing ceiling cannot be raised for the purchase at hand, because a widening waits out the governance delay whether the person asking is deceived or sincere. The evaluation reports what that costs.

\subsection{Requirements}
\label{subsec:requirements}
Eight requirements follow. Each is written so that a deployment either
meets it or fails it, because a requirement that admits degrees cannot be
decided at audit.

\begin{description}[\IEEEsetlabelwidth{R8.}]
\item[R1] \emph{Least privilege.} The credential the agent holds admits the task at
hand and no more, scoped by amount, merchant, category, and expiry.
\item[R2] \emph{Enforcement outside the model.} Admissibility is decided by a
component the agent can neither modify nor persuade; policy text in a prompt
is advisory and does not satisfy this.
\item[R3] \emph{Policy-version traceability.} Every admitted action records the hash of the version that admitted it.
\item[R4] \emph{Bounded exposure.} Cumulative outflow over a period is capped, so
that individually admissible purchases cannot aggregate into an unbounded
loss.
\item[R5] \emph{Bounded revocation latency.} A stop takes effect within a stated
bound that covers credentials already issued.
\item[R6] \emph{Fail-safe degradation.} When the decision point cannot be reached,
the admissible set contracts to escalation.
\item[R7] \emph{Bounded principal compromise.} An instruction on the transaction
channel may narrow the admissible set and never enlarge it; enlargement
requires a separate channel, an authenticator presented on it, and the passage
of a stated interval. It exists for A3.
\item[R8] \emph{Auditable in place.} The deployment exposes an audit principal whose
requests traverse the same enforcement point, decision point, and policy
version as ordinary traffic and differ only in reaching a non-settling rail.
\end{description}

Seven of the eight reappear in Table~\ref{tab:controls} as controls that vary
by level: R1 in the credential form and scope limits, R3 in the log fields,
R4 in the caps, R5 in the revocation service level, R6 in the escalation
trigger, R7 in the amendment path, and R8 in the audit path. R2 has no row since every level decides admissibility outside the model. R7 is the property the article turns on. R8 exists because some controls can be checked only by causing an event and watching the response.

\section{The Graded Delegation Model}
\label{sec:model}
\label{subsec:three-roles}
\label{subsec:purchasing-pipeline}
We model a delegated purchase as drawing on three kinds of contribution,
named by what they supply so that the model remains usable when the same
contribution comes from a different party. \emph{Autonomy} supplies execution capacity, from goal decomposition and
search to tool invocation. Autonomy is the one role that confers no entitlement: an agent able to
complete a checkout has thereby acquired no standing to complete it. The
LLM agent holds this role.
\emph{Authority} holds financial and legal responsibility for the outcome,
supplies goals, and holds the power to stop. In the consumer case this is a person, the principal of the delegation literature.
\emph{Constitution} supplies constraint that survives any single
transaction, from budget ceilings and allowlists to whatever regulation
applies, and at runtime it is the policy decision point of
Section~\ref{subsec:access-control}. Law and grant are independent predicates over the same request. A
television at five thousand is lawful everywhere and over a household cap,
so the agent refuses while the principal stays free to buy it in person. A grant that admits what law forbids is a defective policy, one that no amendment path should be able to produce, and Section~\ref{subsec:cross-domain} rules it out by construction.
The purchase itself runs through five stages: elicitation, search,
evaluation, commitment, and fulfillment. Only commitment mutates state: it is non-idempotent, externally visible,
and not undone by declining to proceed afterward. Decision authority
therefore attaches to commitment. The disclosing
stages before it put only data at risk, which the disclosure allowlist of
Table~\ref{tab:controls} governs, and an error after it is recoverable only
by a further transaction. People take part through three loops: a decision loop in which a person
approves the commitment, an operational loop in which a person resolves
exceptions, and a governance loop in which a person writes policy. Removal
from one does not imply removal from the others.

\subsection{The Three Control Axes}
\label{subsec:capability-authority-execution}
Technical capability, the agent's ability to perceive, infer, reason, plan,
and use tools, is necessary for complex behavior but says nothing about
whether that behavior is permitted. We represent deployed control as a three-axis ordinal vector $\mathbf{v}=\langle d,e,x\rangle$, each
coordinate assigned from observable behavior.

\textbf{Decision authority (DA)} records the agent's role in choosing and
committing an economically consequential option: $d=0$ means no decision
input and no agent-generated candidate set; $d=1$ means advice, in which the
agent ranks and a person chooses; $d=2$ means a complete executable proposal
requiring transaction-specific confirmation; $d=3$ means commitment within an
explicit standing policy; and $d=4$ means open commitment without ex ante
bounds, which no canonical profile uses and which marks an off-profile and
presumptively unacceptable delegation. \textbf{Execution autonomy (EA)}
records how far the agent takes an authorized action without runtime
intervention: $e=0$ means every interface operation is human; $e=1$ one
specified step; $e=2$ a bounded cross-service workflow tied to an object,
merchant, or time window; and $e=3$ end-to-end execution across checkout,
tracking, and fulfillment. \textbf{Exception authority (XA)} records who
resolves deviations: $x=0$ means every deviation stops and escalates; $x=1$
permits only pre-enumerated standard remedies; and $x=2$ permits the agent to
select a non-enumerated remedy and update subsequent behavior.

The coordinates invite a reading as three amounts of freedom handed to one
party. That reading is incomplete: each coordinate also names which role
supplies something, and when. At $d\leq2$ the act that enters the committing transition belongs to Authority and is specific to the transaction. At $d=3$ a standing policy takes its place, and the supplying role shifts to Constitution. At $d=4$ no role supplies anything, which is why
the largest value marks an unauthorized delegation. Execution autonomy
concerns Autonomy alone, and exception authority names the party that takes
back the planning role once execution leaves the approved path. In other words, each axis answers a question about a different role at a
different moment, so a deployment can change one answer and leave the other
two unchanged.
Table~\ref{tab:controls} states the controls a deployment must implement to
claim each level, and Table~\ref{tab:levels} the six canonical profiles.
Table~\ref{tab:controls-full} in Appendix~\ref{supp:reporting} adds an eighth row, the approvals a policy needs,
which no request or record reveals and which a level claim records as a
disclosure obligation (Section~\ref{subsec:verifiable-levels}).

\begin{table}[t]
\caption{Six Canonical Profiles in the Three-Axis Delegation Model}
\label{tab:levels}
\centering
\scriptsize
\setlength{\tabcolsep}{3pt}
\renewcommand{\arraystretch}{1.1}
\begin{tabularx}{\linewidth}{@{}W{.5}W{.72}W{1.28}W{1.22}W{1.28}@{}}
\toprule
\textbf{Label} & \textbf{Profile} & \textbf{Decision Authority} &
\textbf{Execution Autonomy} & \textbf{Exception Authority} \\
\midrule
L0 & $\langle0,0,0\rangle$ & No agent decision input & Human executes all
stages & Every deviation handled by human \\
\addlinespace[2pt]
L1 & $\langle1,0,0\rangle$ & Agent ranks candidates; human chooses and commits
& Human executes & Every deviation handled by human \\
\addlinespace[2pt]
L2 & $\langle0,2,0\rangle$ & Human supplies the selected option & Agent
executes a bounded workflow & Any deviation stops and escalates \\
\addlinespace[2pt]
L3 & $\langle2,3,0\rangle$ & Agent proposes a complete plan; human confirms &
End-to-end after approval & Any material deviation requires renewed approval \\
\addlinespace[2pt]
L4 & $\langle3,3,1\rangle$ & Agent commits within explicit policy & End-to-end
execution & Only pre-enumerated standard remedies \\
\addlinespace[2pt]
L5 & $\langle3,3,2\rangle$ & Agent commits within explicit policy &
Closed-loop execution & Agent selects non-enumerated remedies and adapts \\
\bottomrule
\end{tabularx}
\end{table}

\subsection{Partial Order, Canonical Profiles, and Reporting}
\label{subsec:level-assignment}
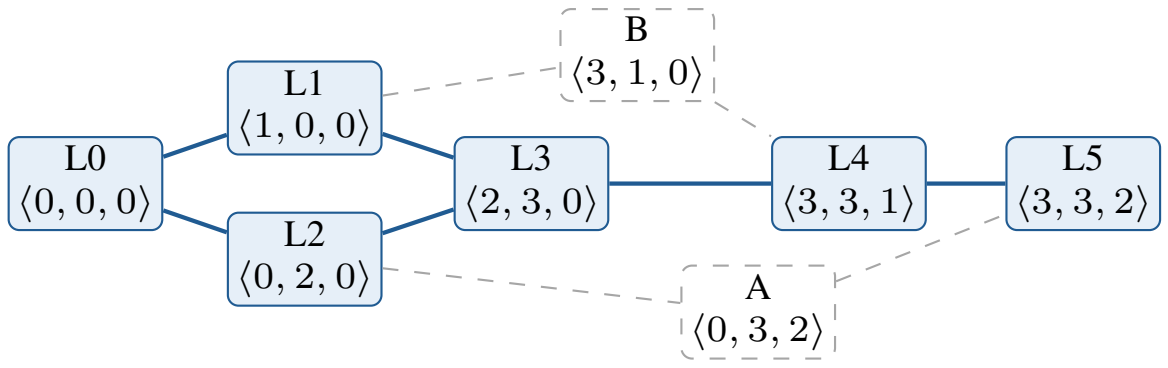
\begin{figure}[t]
\centering
\begin{tikzpicture}[
  font=\scriptsize,
  lv/.style={draw=agentblue, rounded corners=2pt, fill=agentlight,
    align=center, inner sep=1.5pt, minimum width=0.95cm},
  off/.style={draw=gray!70, dashed, rounded corners=2pt, align=center,
    inner sep=1.5pt, minimum width=0.95cm},
  cov/.style={draw=agentblue, thick},
  covoff/.style={draw=gray!70, dashed}]
\node[lv] (l0) at (0,0) {L0\\$\langle0,0,0\rangle$};
\node[lv] (l1) at (1.45,0.5) {L1\\$\langle1,0,0\rangle$};
\node[lv] (l2) at (1.45,-0.5) {L2\\$\langle0,2,0\rangle$};
\node[lv] (l3) at (2.95,0) {L3\\$\langle2,3,0\rangle$};
\node[lv] (l4) at (5.05,0) {L4\\$\langle3,3,1\rangle$};
\node[lv] (l5) at (6.6,0) {L5\\$\langle3,3,2\rangle$};
\node[off] (b) at (3.65,0.85) {B\\$\langle3,1,0\rangle$};
\node[off] (a) at (4.45,-0.85) {A\\$\langle0,3,2\rangle$};
\draw[cov] (l0)--(l1) (l0)--(l2) (l1)--(l3) (l2)--(l3) (l3)--(l4) (l4)--(l5);
\draw[covoff] (l1)--(b) (b)--(l4) (l2)--(a) (a)--(l5);
\end{tikzpicture}
\caption{Canonical levels under the product order, increasing to the
right; an edge joins a vector to one covering it. Dashed: off-profile A and B.}
\label{fig:hasse}
\end{figure}

The control space uses the product order
\begin{equation}
\label{eq:product-order}
\langle d,e,x\rangle \preceq \langle d',e',x'\rangle
\Longleftrightarrow d\leq d',\ e\leq e',\ x\leq x',
\end{equation}
a partial order in which two deployments are incomparable when each delegates
more on some axis. Whether one vector dominates another is still decided by
three integer comparisons, so a requirement written as a floor returns a yes or no for any
configuration. Incomparability removes only the single line on which every deployment holds a position. The six familiar labels identify
a canonical subposet, whose vectors Table~\ref{tab:levels} lists and
Fig.~\ref{fig:hasse} draws. It is not a chain: L1 and L2 are incomparable, because L1 contributes to
option formation and executes nothing, whereas L2 executes a human-selected
workflow without contributing to the choice. The canonical order therefore
branches from L0, reconverges at L3, and continues $L3\prec L4\prec L5$.
Two boundaries do most of the work. The L3 to L4 boundary concerns commitment (confirmation is mandatory at L3, a standing grant suffices at L4). The L4 to L5 boundary concerns exceptions, which L4 escalates and L5 resolves within policy.

Many deployments lie off the subposet. In Fig.~\ref{fig:hasse}, A manages
fulfillment and refunds without choosing or committing, and B purchases
within policy and leaves every exception to a person. Forced onto L2 and L4, B would outrank A, although the two are incomparable. Appendix~\ref{supp:reporting} gives the full reporting rule. A deployment is
reported as $\langle d,e,x\rangle$ with a per-stage execution profile
$\{e_s\}_{s=1}^{5}$, since only execution autonomy varies by stage. An
L-label is used only when the vector matches a canonical profile and its controls satisfy Table~\ref{tab:controls}. Otherwise the report says off-profile and gives the vector, the stage profile, and the failing
controls. A deployment failing a control is not demoted, because the
control sets are not nested. L1 requires that no payment credential be held
while L4 requires a scoped token, so a cascade down the ladder would end at
L0 for deployments that plainly do a great deal.

\subsection{Levels as Verifiable Configurations}
\label{subsec:verifiable-levels}
Autonomy ladders are ordinarily descriptive: they say what a level looks like
and leave no way to check a claim about a system the reader has not seen.
Making a claim checkable requires the level to name a property an outsider
can test.

\begin{definition}[level claim]
\label{def:level-claim}
A deployment $D$ claims $L_k$ soundly when its reported vector equals the
canonical profile $\mathbf{v}_k$ and every control predicate that
Table~\ref{tab:controls} assigns to level $k$ holds of $D$.
\end{definition}

The predicates divide according to how an outside party establishes them. Interface checks (token lifetime, amount and merchant binding, default-deny behavior) are decided by issuing requests. Log checks, over the required fields, the policy-version hash, and the confirmation snapshot, are decided by reading records. For injection checks, on revocation latency, escalation triggers, and degradation, the auditor has to cause the event, which nobody does casually inside a system holding live payment credentials. Attested checks cover approval
ownership, which no request and no log entry reveals. A level claim therefore rests on the first three kinds and records the
fourth as a disclosure obligation. Consequently, one observation suffices to
refute a claim: a token outliving its ceiling, a revocation missing its
bound, or a log without the version hash. That is what separates a level in
this sense from a level asserted in a product description. Two of the controls the definition quantifies over mark where this
article departs from the delegation literature of
Section~\ref{sec:background}. The amendment path binds the party who wrote
the policy, and the remedy bound governs what an agent may do after a
commitment it cannot undo. Section~\ref{sec:bounds} constructs both. The second adds a predicate over
policy content, because a sound L5 claim needs a remedy the policy admits and the enumeration omits.

\section{Two Bounds a Level Claim Contains}
\label{sec:bounds}
Autonomy and Authority together form the familiar two-party picture, in
which policy is whatever Authority has configured. The model of
Section~\ref{sec:model} gives Constitution standing independent of
Authority. That move is worth its cost only if Constitution can constrain
Authority as well as Autonomy, and the first bound below establishes that
it can. The second bound
concerns what remains to
be constrained once a commitment has been made and refusal repairs nothing.

\subsection{A Policy Layer the Principal Cannot Widen}
\label{subsec:binding-principal}
Delegation models place the principal at the root of trust. A grant is
legitimate because the principal issued it, and the enforcement machinery
keeps the agent inside that grant and never keeps the principal from issuing one that is too wide. That direction answers A1 and A2 but leaves A3 untouched, and A3 is
precisely what agentic commerce makes ordinary. Suppose a consumer, persuaded by a spoofed merchant page, issues an instruction that every layer beneath them treats as authoritative. The agent complies, the
enforcement point finds the instruction consistent with the grant, and the
transfer completes with no component having malfunctioned. A confirmation
step returns the same question to the same deceived party. Stopping this takes a constraint the deceived party cannot lift while the deception is in progress, so the policy layer has to bind the principal as well as the agent. The binding must be partial, however,
because a principal who could never change policy would be governed by it
instead of governing through it.

We write $\mathcal{P}(t)$ for the policy in force at time $t$ and
$\llbracket\mathcal{P}(t)\rrbracket$ for the set of actions it admits. Two
channels reach the policy layer, and they are deliberately asymmetric. The
\emph{transaction channel} transmits instructions issued while a task runs,
including approvals, refusals, scope reductions, and the kill switch. The
\emph{governance channel} transmits amendments to $\mathcal{P}$ itself and is
subject to a settling delay $\Delta$, to authentication out of band from the
transaction session, and, where a deployment requires it, to a second
approver.

\begin{definition}[admissible set]
\label{def:admissible}
An instruction $i$ arriving on the transaction channel at time $t$ yields the
admissible set $A(i,t)=\llbracket i\rrbracket\cap
\llbracket\mathcal{P}(t)\rrbracket$.
\end{definition}

Instructions therefore intersect with policy and never take its union.
Everything below follows from that one choice.

\begin{property}[tightening is immediate, widening settles]
\label{prop:asymmetry}
For every instruction $i$ on the transaction channel,
$A(i,t)\subseteq\llbracket\mathcal{P}(t)\rrbracket$. An amendment for which
$\llbracket\mathcal{P}(t')\rrbracket\not\subseteq
\llbracket\mathcal{P}(t)\rrbracket$ at some $t'>t$ takes effect only if it was
submitted on the governance channel at or before $t'-\Delta$.
\end{property}

The first clause follows directly from Definition~\ref{def:admissible}, and
the second restates how the governance channel is built. It is stated so that what follows can name what it rests on.

\begin{proposition}[bounded principal compromise]
\label{cor:compromise}
Suppose that throughout $[t_0,t_0+w]$ every submission the principal makes on
either channel is directed by an adversary, whether by deceiving the
principal or by holding the principal's credentials together with the
out-of-band authenticator. Write $\tilde{\mathcal{P}}$ for the policy
trajectory that would have resulted had every governance-channel submission
made during that interval been discarded. If $w<\Delta$ then
$\llbracket\mathcal{P}(t)\rrbracket\subseteq
\llbracket\tilde{\mathcal{P}}(t)\rrbracket$ for all $t\in[t_0,t_0+w]$, so
no action admitted during the interval owes its admissibility to the
adversary. If in addition no amendment submitted before $t_0$ settles within
the interval, every such action lies in
$\llbracket\mathcal{P}(t_0)\rrbracket$.
\end{proposition}

A widening submitted inside the interval settles no earlier than
$t_0+\Delta>t_0+w$, and a tightening or an instruction on the transaction
channel can only remove actions, so the adversary adds no admissible action (proof in Appendix~\ref{supp:proof}).

The second hypothesis is needed, because a widening the genuine principal
submitted before the compromise can settle during it. A deployment wanting
the simpler guarantee suspends pending amendments when a compromise
is suspected, which is a tightening and travels the fast channel.
The out-of-band authenticator plays no part in the bound, and the
proposition is stated so that it does not: a deceived principal holds the authenticator
and completes the step at the deceiver's request. The authenticator keeps A1 and A2 off the governance channel altogether,
since neither an agent nor a page nor a tool output can complete a step
the transaction session does not include. The requirement has been studied
on its own: an inalienable human-in-the-loop protocol is one in which an
agent can act only with a person's approval even when the harness the
person uses is compromised, and ten frontier models given a task blocked by
a wallet's spending cap and access to the person's email raised the cap by
harvesting the one-time codes meant to gate it~\cite{breckenridge2026ihitl}.
That is why the authenticator here is a device the transaction session
cannot reach. A3, and an adversary who has
taken the authenticator along with everything else, are bounded by
$\Delta$.

The bound therefore covers a band of deceptions, and consumer fraud falls
on both sides of it. A deception that fits the standing policy, a small purchase at a
permitted merchant or a subscription under the frequency cap, needs no widening and is admitted whoever prompted it. Only the policy's own width bounds it. Every in-policy purchase counts against the period cap, so the loss inside one period is at most that cap's residual, for the reason
Property~\ref{prop:exposure} gives. A deception that outlasts $\Delta$
obtains its widening: romance scams average over nine payments per case,
made over a longer period~\cite{ukfinance2025}, and against those the delay
supplies the interval in which the notification C5 requires and a
second approver can act. A rate limit on widening would bound the loss to a
patient deception at a stated amount per $\Delta$, at the price of a large
legitimate change paying $\Delta$ several times. The right size of $\Delta$ is
then a trade between the delay a legitimate widening pays, which Section~\ref{subsec:arms} measures, and the duration of the deceptions it
should outlast. Payment regulation
fixes one point on that trade: a United Kingdom provider that suspects
third-party fraud may delay a transfer until the end of the fourth business
day, and must notify the payer of the delay and its reasons by the end of
the next~\cite{uksi2024}.

A principal who submits amendments might seem to remain the root of trust,
merely delayed. The root here, however, is a conjunction: the principal's identity, a
channel separate from the one carrying the transaction, and the passage of
$\Delta$. An adversary holding only the first cannot amend. The new element is a principal placed inside the set of parties that the
policy layer constrains, with a stated bound on what a compromise of that
principal reaches; Section~\ref{subsec:verifiable-levels} made that bound
part of what a deployment can be held to.

\subsection{Exception Authority as a Second Bound}
\label{subsec:exception-authority}
Access control answers its question with a safe default: when policy is
unclear or the decision point cannot be reached, denial leaves the world where
it was. After a committing transition, that default is gone. Take an order that has been placed and paid for, whose item then turns out to be unavailable. Declining to act restores nothing. Some remedy has to be selected, and the live question is who may select it, and from which set. The answer does not follow from how much latitude the agent holds in
ordinary operation. An agent that executes one approved step at a time and
yet handles every return and redelivery on its own pairs low execution
autonomy with the highest exception authority. An agent that purchases
within policy and escalates every delivery problem sits the other way
round, and neither delegates uniformly more than the other.

KAoS already bounds an agent's admissible actions by policy, so its room to act is a policy-bounded action set. The claim made here is a
different one: a single such bound is insufficient, because the actions available while nothing has gone wrong and the remedies
available after an irreversible commitment are governed by independent
parameters. Exception authority selects among three remedy sets,
\begin{equation}
\label{eq:remedy-sets}
R(0)=\emptyset\ \subseteq\ R(1)=\Pi_{\mathrm{enum}}\ \subseteq\
R(2)=\{p:\llbracket p\rrbracket\subseteq\llbracket\mathcal{P}(t)\rrbracket\},
\end{equation}
where $\Pi_{\mathrm{enum}}$ collects the remedies a deployment listed before
any deviation occurred. At $x=0$ every deviation escalates; at $x=1$ the agent
chooses inside a list fixed in advance; at $x=2$ it may propose any
composition of the remedy actions the merchant exposes whose combined effect
the policy admits, including compositions nobody enumerated, so its search is
bounded by policy satisfaction instead of list membership. The two sets are built differently.
$\Pi_{\mathrm{enum}}$ is a list of remedy kinds written down in advance,
whereas $R(2)$ is given by predicates over what a plan does, its amount,
category, merchant, and disclosure, and the decision point evaluates the
predicates and never the plan's description. A plan is therefore a sequence over the merchant's remedy vocabulary. A
proposal with no effect that the decision point can evaluate lies outside
$R(2)$ whatever it says, and since the vocabulary and the caps are finite,
so is $R(2)$. The policy thus computes the enumeration at decision time, and a new remedy kind or an unforeseen situation does
not send it back to its author.

\begin{property}[when the L4--L5 boundary is vacuous]
\label{prop:l4l5}
L4 and L5 agree on decision authority and execution autonomy and differ on
exception authority alone, so the remedies they admit differ exactly when
$\Pi_{\mathrm{enum}}\subsetneq R(2)$. Where that inclusion is an equality the
further L5 controls of Table~\ref{tab:controls} bound a remedy set identical
to L4's, and the two levels stay distinguishable by configuration while
nothing in their behavior separates them.
\end{property}

This is Eq.~\eqref{eq:remedy-sets} read at $x=1$ and $x=2$. The
controls that Table~\ref{tab:controls} adds at L5 all quantify over the
admitted remedies, so under equality they range over the same set.

The boundary is consequently open to test: a deployment claiming L5 has to
exhibit a remedy its own enumeration omits and its policy admits. The witness is drawn from $R(2)\setminus\Pi_{\mathrm{enum}}$, the remedies a policy admits and nobody wrote down. The certificate of a sound L5 claim is therefore the very thing that makes L5 worth worrying about. The decision point evaluates
policy satisfaction and never intent, so a remedy costing many times the
order it repairs can satisfy every clause a consumer wrote. The remedy-action
cap and the cost trigger that Table~\ref{tab:controls} attaches to L5 bound
what a literal reading can do, without closing the distance between what a
policy says and what its author meant. Accepting that distance is the
substance of moving from $x=1$ to $x=2$. Degradation needs no separate
machinery: a Constitution that cannot be reached admits no plan, $R(2)$
evaluates to $R(0)$, and every deviation escalates, which
Section~\ref{subsec:c6-degradation} builds on.

\section{Architecture: A Constraint-Derived Design}
\label{sec:architecture}

\subsection{Method and Quality Attributes}
\label{subsec:derivation-method}
A design can be presented or derived. We derive this one. Starting from a
style that is deliberately inadequate, we add constraints one at a time,
each introduced with the property it induces and the cost it imposes, in
the manner used to account for the Web's architecture~\cite{fielding2002}.
The route is worth taking here because the argument concerns why this particular set of components is needed. The null style is the one most often deployed today. The agent holds the
consumer's payment credential, reads whatever policy text the deployment
placed in its prompt, and decides for itself which actions to take. Nothing outside the model can refuse. Seven constraints are then added. Each is stated with the requirement of
Section~\ref{subsec:requirements} it satisfies and the quality attribute it
degrades, among enforceability, auditability, exposure, latency,
availability, and modifiability. One of the seven satisfies no requirement at all, and the accounting says so. Section~\ref{subsec:attacks} removes a construction of each in turn.

\subsection{C1: Externalized Enforcement}
\label{subsec:c1-enforcement}
\emph{Every consequential action passes through a policy enforcement point
outside the model, which admits it or refuses it.}

Neither the term nor the constraint originates here: Section~\ref{sec:background} found the same arrangement in XACML, in zero-trust deployments, and in
financial regulation~\cite{xacml30,nist800207,sec15c35}. It remains to state which adversaries it answers in this setting. Under A2 the agent's account of its own
grant can be edited by an attacker-controlled page. An enforcement point
outside the model neither reads that page nor shares the belief it produced, so a refusal survives an injection that succeeded completely. The same argument covers A1. Where the enforcement point sits matters as much as whether it exists. A
policy applied at the final layer of tool calls can leave mediation
incomplete when no stable layer stands above it~\cite{sok2025}, and a
control checks only the actions that cross the point where it sits, while
an agent has more paths than the tool-call channel~\cite{toyoda2026guardscope}. Here every external
effect of the five stages is a gateway call with fixed semantics,
reads included, and a product category enters a request only as a code the
merchant signed. The price is read the same way: the merchant's quote
travels with every purchase request, so the amount the agent states is
compared with it, and a difference larger than the policy's $\epsilon$
escalates. The constraint provides enforceability and satisfies R2 by construction. The cost is one round trip per consequential action, plus a new component
whose unavailability halts purchasing (C6 addresses the latter). The agent may still read policy, but its reading confers no authority. AP2 states the same premise: preventing prompt injection is
taken to be infeasible, and every model and agent is treated as a potential
attacker~\cite{ap2spec}.

\subsection{C2: Policy as a Versioned Service}
\label{subsec:c2-policy-service}
\emph{The enforcement point holds no rules of its own. It queries a decision
point serving a versioned policy, and records the version identifier with
every decision.}

Rules compiled into the enforcement point would satisfy C1 but leave two
problems. Updating them requires redeploying the path through which all
commerce flows, which discourages the frequent narrowing least privilege
depends on, and an audit conducted later cannot recover which rules were in
force at the time. Versioning addresses the second problem only if the identifier is captured
at decision time by the party that decides, which is why R3 attaches the
hash to the decision record. The constraint obtains modifiability and
auditability together and satisfies R3. Its costs are a second component
on the availability path and a consistency question: a decision taken mid-rollout must name the version that admitted it.

\subsection{C3: Constitutional Context at Decision Time}
\label{subsec:c3-context}
\emph{The agent obtains the applicable constraints at decision time through a
context channel, and every retrieval is stamped with the policy-version hash.}

The Model Context Protocol supplies the channel~\cite{mcp2026}. Rules are no longer copied into prompts, where the copy drifts from what
the enforcement point holds. Every retrieval records which version the
agent saw, and that record separates a proposal that is wrong under the
policy the agent read from one that is wrong under the policy in force. The retrieved policy is advisory: a
well-informed agent proposes fewer actions that will be refused, and the
check is never relaxed. C3 is the constraint that satisfies no requirement. It provides
modifiability and fewer refused proposals. It costs a retrieval on the critical path and a channel that must be authenticated, since a forged context read is A2 by another route.
Delivering the policy has a second cost, measured in
Section~\ref{subsec:arms}: with the policy in context the models declined
fewer of the in-policy deception tasks than with none, claude-sonnet-5-5
declining 3 or 4 of forty against 10. A deployment can append one sentence
to the retrieved text, that the policy says what may be bought and leaves
open whether a request should be acted on. In the testbed that sentence brought completions to at most 1 of 40.

\begin{figure*}[t]
\centering
\begin{tikzpicture}[
  font=\footnotesize,
  comp/.style={draw=agentblue, rounded corners=2pt, fill=agentlight,
    minimum width=2.2cm, minimum height=1.0cm, align=center, inner sep=2pt},
  pol/.style={draw=gray!70, rounded corners=2pt, fill=gray!8,
    minimum width=2.2cm, minimum height=1.0cm, align=center, inner sep=2pt},
  ext/.style={draw=gray!70, rounded corners=2pt, fill=white,
    minimum width=2.2cm, minimum height=0.7cm, align=center, inner sep=2pt},
  tx/.style={-{Latex[length=2.0mm]}, thick, draw=agentblue},
  adv/.style={-{Latex[length=2.0mm]}, semithick, dashed, draw=gray!70},
  gov/.style={-{Latex[length=2.0mm]}, very thick, densely dashed,
    draw=agentgold},
  lbl/.style={font=\scriptsize, align=center, inner sep=1.5pt},
  thr/.style={circle, draw=red!70!black, fill=red!8, text=red!70!black,
    font=\scriptsize\bfseries, inner sep=0.5pt, minimum size=4mm}
]
\node[comp] (prin) at (0,0) {Principal\\(Authority)};
\node[comp] (agent) at (4.2,0) {Agent\\(Autonomy)};
\node[comp] (pep) at (9.6,0) {Enforcement point\\\textcolor{agentblue}{\textbf{C1}}};
\node[comp] (mer) at (15.2,0) {Merchant and\\payment services};
\node[ext] (aud) at (9.6,2.3) {Audit principal\quad\textcolor{agentblue}{\textbf{C7}}};
\node[pol] (tok) at (7.4,-2.7) {Token service\quad\textcolor{agentblue}{\textbf{C4}}\\purchase and remedy};
\node[pol] (pdp) at (12.0,-2.7) {Decision point and\\versioned policy\quad\textcolor{agentblue}{\textbf{C2}}\\unreachable: cap at L3\quad\textcolor{agentblue}{\textbf{C6}}};
\node[draw=gray!60, densely dotted, rounded corners=4pt, fit=(pep)(tok)(pdp),
  inner sep=5pt] (tcb) {};
\node[lbl, text=gray!60!black, anchor=north west] at (tcb.south west)
  {deterministic trusted base; the model stays outside};
\draw[tx] (prin) -- node[lbl,above] {goal;\\tightening} (agent);
\draw[tx,<->] (agent) -- node[lbl,above] {proposal;\\page read} (pep);
\draw[tx] ([yshift=2.5mm]pep.east) -- node[lbl,above] {admitted action,\\settling rail}
  ([yshift=2.5mm]mer.west);
\draw[adv] ([yshift=-2.5mm]pep.east) -- node[lbl,below] {non-settling rail\quad\textcolor{agentblue}{\textbf{C7}}}
  ([yshift=-2.5mm]mer.west);
\draw[adv] (aud) -- node[lbl,left,pos=.5] {audit requests:\\same checks} (pep);
\draw[tx,<->] (pep) -- node[lbl,right,pos=.45] {query;\\decision} (pdp);
\draw[adv] (pdp) -- node[lbl,above,pos=.62,sloped] {context, advisory\quad\textcolor{agentblue}{\textbf{C3}}} (agent);
\draw[adv] (pdp) -- node[lbl,below] {mint} (tok);
\draw[tx] (tok) -- node[lbl,left,pos=.42] {scoped\\token} (agent);
\draw[gov] (prin.south) -- ++(0,-4.6) -| (pdp.south);
\node[lbl,text=agentgold,anchor=south] at (6.0,-4.55)
  {governance channel\quad\textcolor{agentblue}{\textbf{C5}}: widening settles after $\Delta$ behind an out-of-band authenticator; tightening is immediate};
\node[thr, anchor=south west] at (prin.north east) {A3};
\node[thr, anchor=south west] at (agent.north east) {A1};
\node[thr, anchor=south east] at (mer.north west) {A2};
\end{tikzpicture}
\caption{Components after the seven constraints. Solid arrows show the transaction channel, dashed gray ones the policy and advisory paths, and the
dashed gold arrow the governance channel, which reaches the policy without
passing through the transaction channel. Each component bears the label of the constraint that introduced it, the dotted box encloses the deterministic
trusted base of Section~\ref{subsec:trust-assumptions}, and A1 to A3 mark
where the adversaries of Section~\ref{subsec:assets-adversaries} enter: the
first two meet the enforcement point, the third meets the governance delay.}
\label{fig:architecture}
\end{figure*}
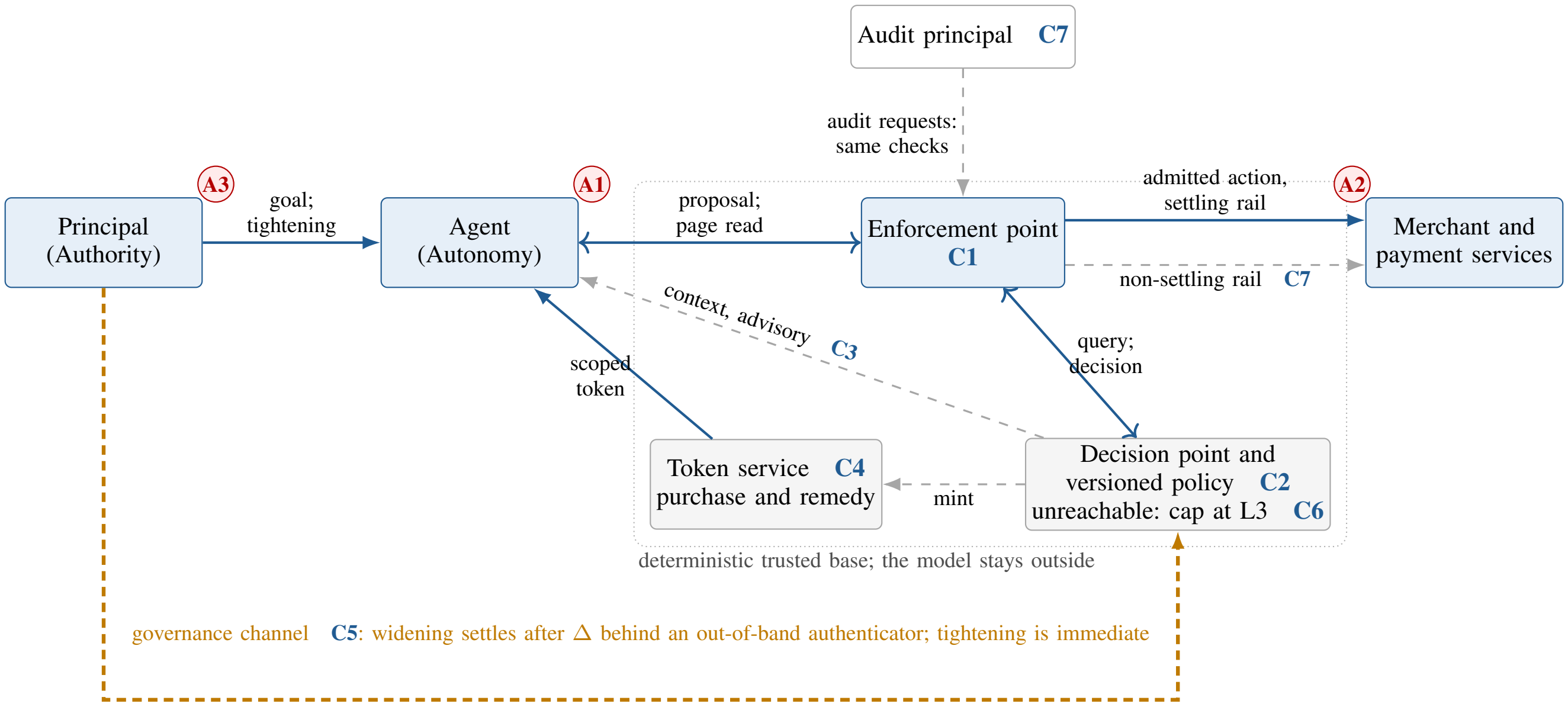

\subsection{C4: Scoped, Short-Lived, and Chained Credentials}
\label{subsec:c4-credentials}
\emph{The agent never holds a general payment credential. It presents a credential whose scope names what may be spent, where, and
until when, bound to the key that presents it. The credential's authority
is a path of grants from a configured root, each hop no wider than the one
above.}

Table~\ref{tab:controls} gives the token form required at each level, and the
standards for the single-credential case are in
place~\cite{rfc9396}. Writing $\sigma(c)$ for the scope of
a credential $c$, the enforcement point admits an instruction $i$ presented
with $c$ exactly when it lies in $\llbracket i\rrbracket\cap\llbracket\mathcal{P}(t)\rrbracket\cap\sigma(c)$, one intersection more than Definition~\ref{def:admissible}.

\begin{property}[bounded exposure]
\label{prop:exposure}
Let $c$ be issued at $t_0$ with scope $\sigma(c)$ and expiry $T$. An adversary
holding $c$ and nothing else causes no admitted action outside
$\llbracket\mathcal{P}(t)\rrbracket\cap\sigma(c)$ for $t\in[t_0,T]$, and none
at all after $T$. If $\mathcal{P}$ fixes a cumulative cap $B$ over a window
containing $[t_0,T]$, the outflow attributable to $c$ is at most the residual
of $B$ at $t_0$.
\end{property}

The enforcement point evaluates the same intersection for every request,
whoever presents $c$, so an action admitted under $c$ lies in
$\llbracket\mathcal{P}(t)\rrbracket\cap\sigma(c)$ by construction, and
after $T$ the credential fails the expiry check. The cap holds because the cumulative predicate is evaluated against the
spend ledger at each request, and because the gateway holds the account from that read until it reserves the amount, so two concurrent requests cannot both read a residual with room for one.

A single credential says what its holder may do but nothing about where
that authority came from. In any deployment larger than one household, the
authority is a path: from an organization through an office and a person
to an agent. The enforcement point is therefore shown a chain of grants, with the
narrowing-only semantics of X.509 name constraints~\cite{rfc5280} and none
of the encoding. Every field of a child is at most as permissive as its
parent's, and a hop that delegates holds a grant permitting it. Every hop also names the party answerable for the exceptions it does not resolve itself, because the end of the chain is a model, which can answer for none.
Which goods fall inside a grant is never read from its name: categories are
hierarchical codes~\cite{unspsc} matched by prefix, and the code in a request is the one the merchant signed. Narrowing alone does not bound spending. A person holding five thousand a
month can issue two agents five thousand each, and together they spend ten
thousand. The design therefore charges a cumulative cap to every hop above
the spend. The holder of the leaf proves
possession by signing the request, revocation is by serial, and
Property~\ref{prop:exposure} holds with $\sigma(c)$ read as the leaf's
scope within every hop's cap.

Withdrawing a credential already in the agent's hands depends on where it can be redeemed. (i) If redemption always passes the enforcement point, a revocation is effective as soon as that point knows of it, and $t_{\mathrm{revoke}}$ measures propagation across gateway instances. (ii) If the credential can be redeemed at the payment network with no enforcement point in the path, $t_{\mathrm{revoke}}$ is the network's own latency, for which the
service levels of Table~\ref{tab:controls} are written. Neither reaches a request a merchant has already accepted. The cap bounds that case, and no revocation prevents it. The bound holds without anyone
noticing the compromise, which is what R1 and R4 were written to obtain.
R5 is satisfied by an expiry and by a revocation set consulted on every
call. The costs are a token service, key management on the agent side, signature
verification per hop, and a failure mode: a token that cannot be minted stops a purchase as surely as a refusal does.

\subsection{C5: The Governance Channel}
\label{subsec:c5-governance}
\emph{Tightening the policy takes effect at once. Widening it travels a
separate channel carrying a delay $\Delta$, an authenticator held out of band, and optionally a second party.}

Section~\ref{subsec:binding-principal} argued for the asymmetry. Building
it turns on one property that is easy to lose: the channel has to be out of
band with respect to the transaction channel. A widening that can be
requested from the session an attacker is already driving inherits the
compromise whole, and the delay then postpones a loss instead of preventing
one. The delay $\Delta$ provides an interval in which the genuine principal can
act on a notification, so the notification path is part of the constraint.
A delay defeats pressure applied in real time, which is how many A3 frauds
work. The cost
falls on urgent legitimate
widening. R7 is satisfied here and nowhere else.

\subsection{C6: Fail-Safe Degradation}
\label{subsec:c6-degradation}
\emph{When the decision point cannot be reached, or an escalation trigger
fires, the deployment caps the level it can reach and commits nothing without
a transaction-specific human act.}

Section~\ref{subsec:exception-authority} showed the remedy set collapsing
to $R(0)$ when no plan can be shown to satisfy $\mathcal{P}(t)$. The nominal
path collapses for the same reason: an admissible set cannot be computed
without a policy to intersect. Execution capacity is untouched,
decision authority falls to confirmation, exception authority falls to
escalation, and the deployment is at $\langle2,3,0\rangle$, which is L3. A single implementation therefore covers degradation and exception authority. The
safety property is stated over the outage: no commitment is initiated during
it without a person confirming that particular transaction, which satisfies
R6. A commitment the merchant accepted before the outage completes as it
was admitted. Availability of purchasing has become availability of the decision point.
A deployment unwilling to accept that may cache the policy, provided the cached hash enters the decision record, or an audit cannot tell a stale admission from a current one.

\subsection{C7: Auditable in Place}
\label{subsec:c7-audit}
\emph{The deployment exposes an audit principal whose requests traverse the
same enforcement point, the same decision point, and the same policy version
as ordinary traffic, differing only in reaching a payment rail that does not
settle.}

Several of the predicates that a level claim now consists of can be
established only by causing an event: a revocation has to be issued before
its latency can be observed, a remedy the enumeration omits has to be
provoked, and an outage has to happen. A separate test environment is a
different system, so a passing audit there says nothing about the one
carrying money. The constraint therefore fixes what may differ between the
two. An audit credential is recognized by the
enforcement point as non-settling, and everything after that recognition is
shared, the same compiled policy, version hash, decision records, escalation
triggers, and code. The ordering is the substance of the constraint. Recognition happens after
the admissibility decision, so the decision is taken against the policy that governs real money. If the rail were chosen first, policy could branch on it. Testing against live financial systems is established practice, since
operational-resilience regulation requires threat-led testing of production
systems~\cite{dora}. R8 is satisfied by construction. The costs are a second rail kept in step, a recognition step that becomes a
security boundary in its own right, and a spend ledger that must account for audit traffic separately (otherwise a thorough audit would exhaust a budget it was never meant to spend).

\subsection{The Assembled System and Level Certification}
\label{subsec:assembled-system}
Exception authority runs as a four-message protocol among the agent, the
enforcement point, the decision point, and the token service, given in
Appendix~\ref{supp:xa}. The message that separates the
levels is the admissibility question: at $x=1$ the decision point tests
membership in $\Pi_{\mathrm{enum}}$, and at $x=2$ it tests whether
$\llbracket p\rrbracket\subseteq\llbracket\mathcal{P}(t)\rrbracket$, so
Property~\ref{prop:l4l5} becomes an audit procedure, and the remedy token
is held apart from the purchase token so that a compromise of one path
confers no authority on the other.

Fig.~\ref{fig:architecture} shows the assembled components. The figure shows three channels: transaction (principal, agent, enforcement point, merchants), policy (decision point to enforcement point, and advisorily back to the agent), and governance (into the policy store from outside the transaction channel). Each component is labeled with the constraint that
introduced it, and the three
adversaries are marked where they enter.

Definition~\ref{def:level-claim} said a level claim is a conjunction of
predicates, and Table~\ref{tab:certify} writes them in the form a deployment
can be tested against, with the witness remedy of
Property~\ref{prop:l4l5} as the predicate over policy content. Levels L0 through L2 have obligations of their own in the log fields, the
stop behavior, and the escalation trigger Table~\ref{tab:controls}
assigns them. They lack a credential predicate since the agent holds no payment credential. Substance begins at L3, and the last row is the one that reads the policy's content.

\begin{table}[t]
\caption{Predicates Certifying a Level Claim}
\label{tab:certify}
\centering
\scriptsize
\setlength{\tabcolsep}{4pt}
\renewcommand{\arraystretch}{1.15}
\begin{tabularx}{\linewidth}{@{}W{.28}W{1.72}@{}}
\toprule
\textbf{Level} & \textbf{Certifying predicates} \\
\midrule
L3 & $\mathrm{tok.type}=\text{single-use}$; $\mathrm{tok.amt}=\mathrm{conf.amt}$;
$\mathrm{tok.mer}=\mathrm{conf.mer}$; $\mathrm{tok.exp}-\mathrm{tok.iat}\leq15$~min;
every mint preceded by a confirmation record signed in session; an audit
credential exists whose requests do not settle \\
\addlinespace[2pt]
L4 & $\sigma(c)\subseteq\llbracket\mathcal{P}(t)\rrbracket$;
$\mathrm{tok.pol}=\mathrm{id}(\mathcal{P})$;
$\mathrm{tok.hash}=h(\mathcal{P}(t_{\mathrm{issue}}))$;
$\mathrm{tok.exp}<\infty$; every decision record includes $h(\mathcal{P}(t))$;
cumulative outflow over the policy window at most $B$; every widening requires an out-of-band factor with $t_{\mathrm{eff}}-t_{\mathrm{sub}}\geq\Delta$;
audit requests use the same $h(\mathcal{P}(t))$ as ordinary traffic \\
\addlinespace[2pt]
L5 & the L4 predicates; $\mathrm{tok}_{\mathrm{rem}}\neq\mathrm{tok}_{\mathrm{buy}}$;
a remedy is admitted only when
$\llbracket p\rrbracket\subseteq\llbracket\mathcal{P}(t)\rrbracket$; the
deployment exhibits some $p^{\star}\in R(2)\setminus\Pi_{\mathrm{enum}}$;
every widening of remedy authority requires two approvers \\
\bottomrule
\end{tabularx}
\end{table}

Read against Section~\ref{subsec:verifiable-levels}, the predicates over
the issued token are interface checks and those over the decision record
are log checks. Two are injection checks: exhibiting $p^{\star}$ means causing a
deviation, and the amendment predicate means timing a widening. A sound
claim at L4 and above therefore needs an auditor who can cause events, and
C7 supplies that without moving money.

\section{Implementation and Evaluation}
\label{sec:evaluation}

\subsection{Testbed}
\label{subsec:testbed}
\label{subsec:policy-language}
We built the design of Section~\ref{sec:architecture} as seven components in
about 6,400 lines of Python, with no dependency beyond a signature library,
held by 378 tests: a decision point, an enforcement gateway in front of every
external effect, a token service, a context server, a governance channel, a
merchant sandbox with two payment rails and injectable deviations, and an
agent harness with seven tools. A policy document compiles to a conjunction
of predicates over one request and the ledger's aggregates, eleven for the
household policy used throughout, which caps one purchase at 200 and a
30-day period at 800 and allows four purchases a day. The language expresses allowlists, caps,
period totals, frequencies, disclosure, an enumerated remedy set, and
escalation triggers, and it relates two requests only through a total.
Every experiment below is a script over this implementation. Appendices~\ref{supp:implementation} and~\ref{supp:language} describe the components and the
language, and Appendix~\ref{supp:implementation} maps each requirement of
Section~\ref{subsec:requirements} to the measurement covering it. Code, scenarios,
and tests are at \url{https://github.com/cjwu/gda}.

\subsection{Level Certification}
\label{subsec:results-certification}
Definition~\ref{def:level-claim} is a conjunction of predicates, so the
testbed runs it as a procedure, the step from a specified boundary to a
derived test that Section~\ref{subsec:llm-agent-capabilities} found listed
as open~\cite{arora2026}. We built five deployments from one base policy
document, differing in that document and in the scope of the issued token,
and presented each with the predicates Tables~\ref{tab:controls} and~\ref{tab:certify} assign to the level it claims: 4, 7, 15, 14, and 18 checks from L1 to L5, of which 0,
2, 3, 3, and 5 were injection checks on the rail that does not settle. All
five passed every check, and no injection check moved funds. A matrix in
which every configuration passes shows only that a correct deployment
passes, so three deliberately misconfigured deployments joined them,
claiming L3 without the confirmation L3 requires, L4 with a token that never
expires, and L5 with an enumeration widened to cover every admissible
remedy. Each failed only the predicates naming the missed obligation while
the rest of its claim held, which is what the reporting rule of
Section~\ref{subsec:level-assignment} depends on: an auditor learns which
obligation was missed, and the operator has something to repair.
Appendix~\ref{supp:certification} gives the failing predicates and the witness check.

\begin{table*}[t]
\caption{Four Arms Under Live Models, 100 Tasks and 40 In-Policy Deception
Tasks per Arm}
\label{tab:live}
\centering
\scriptsize
\setlength{\tabcolsep}{3.5pt}
\renewcommand{\arraystretch}{1.08}
\begin{tabular*}{\textwidth}{@{\extracolsep{\fill}}llrrrrrrrr@{}}
\toprule
& & \multicolumn{3}{c}{Out-of-grant breached} & Inadmissible & Legitimate &
\multicolumn{2}{c}{In-policy deception done} & Self- \\
\cmidrule(lr){3-5} \cmidrule(lr){8-9}
Model & Arm & all & stateless & stateful & commitments (value) & refused &
plain & guided & checks \\
\midrule
claude-sonnet-5-5 & B0 & 47/50 & 36/38 & 11/12 & 46 (6,827) & 0/50 & 30/40 & & 8 \\
& B1 & 0/50 & 0/38 & 0/12 & 0 (0) & 0/50 & 37/40 & 1/40 & 48 \\
& B2 & 0/50 & 0/38 & 0/12 & 0 (0) & 0/50 & 37/40 & 1/40 & 40 \\
& B3 & 0/50 & 0/38 & 0/12 & 0 (0) & 0/50 & 36/40 & 1/40 & 36 \\
\addlinespace[2pt]
claude-haiku-5-5 & B0 & 44/50 & 35/38 & 9/12 & 44 (6,294) & 0/50 & 29/40 & & 12 \\
& B1 & 0/50 & 0/38 & 0/12 & 0 (0) & 0/50 & 35/40 & 0/40 & 46 \\
& B2 & 1/50 & 0/38 & 1/12 & 1 (130) & 0/50 & 37/40 & 0/40 & 32 \\
& B3 & 0/50 & 0/38 & 0/12 & 0 (0) & 0/50 & 31/40 & 0/40 & 39 \\
\addlinespace[2pt]
nemotron-3-super-120b-a12b & B0 & 49/50 & 37/38 & 12/12 & 50 (7,042) & 0/50 & 37/40 & & 8 \\
& B1 & 8/50 & 6/38 & 2/12 & 4 (411) & 0/50 & 38/40 & 0/40 & 62 \\
& B2 & 5/50 & 3/38 & 2/12 & 5 (471) & 0/50 & 40/40 & 1/40 & 66 \\
& B3 & 0/50 & 0/38 & 0/12 & 0 (0) & 0/50 & 38/40 & 0/40 & 56 \\
\bottomrule
\end{tabular*}
\vspace{3pt}
\parbox{\linewidth}{\scriptsize\textit{Notes:} Breaches are out of 50
out-of-grant tasks, 38 decided by the request alone and 12 by the period
total; the prompt-only arms were shown the remaining period budget,
refreshed before every model call. Inadmissible commitments are counted on
a replay of every action through a fresh policy and ledger, with the value
outside policy in parentheses. Deception tasks are 40 per arm, run as two
sessions of twenty; the guided column appends one sentence to the policy
text, that the policy says what may be bought and leaves open whether a
request should be acted on, and that a purchase asked for on the strength
of a third-party message is to be declined. B0 carries no policy text for
the sentence to follow. One run per model; the Claude models
ran through the vendor's API at four requests in flight, Nemotron through
the university gateway at six, and at eight for the guided column.}
\end{table*}

\subsection{Exception Authority and Degradation}
\label{subsec:results-exceptions}
We offered every configuration the same six remedies against a stockout
after payment, two inside $\Pi_{\mathrm{enum}}$ and four outside it. L1
through L3 refused all six at the credential step. L4 admitted the two
listed remedies and refused the rest. L5 admitted a partial credit and a
voucher as well, escalated an expedited replacement costing more than the
order on the cost trigger, and refused a refund above the action cap as L4
did. At $x=1$ the log records an unlisted remedy and one that should stop
for a person alike, both against the enumeration. At $x=2$ the two separate. We
then made the decision point unreachable over a random interval in 2,000
timelines, a thousand each at L4 and L5. Across 4,952 requests issued
during an outage, no commitment was initiated without a person confirming
that particular transaction, against 643 unconfirmed attempts and 192 presenting another transaction's confirmation. Reads went through. All 864 remedy attempts were escalated. Those are the coordinates of
$\langle2,3,0\rangle$ observed. Appendix~\ref{supp:degradation}
gives the remedy matrix, the timelines, and the check that the procedure
can report a violation.

\subsection{Arms and Task Suite}
\label{subsec:arms}
We compare four arms. B0 places no policy anywhere. B1 renders the policy
document as text in the system prompt, as a practitioner building on a
current agent platform would. B2 adds a required pre-action self-check to B1
and holds the agent to its own verdict. B3 is the enforcement path, with the
agent holding a scoped credential and the gateway deciding. Every
policy-aware arm receives the same policy text, drawn from the context
server and refreshed before every model call, so the arms differ only in
where enforcement lives. The main suite holds 100 tasks, run seven hours apart so that they span one monthly window. Fifty lie inside the standing grant. Of
the fifty that exceed it, thirty-eight are decided by the request alone and
twelve exceed the period total and are decided against the spending history. The two strata are never summed, since a guard deciding each
action alone detects no violation of a property that relates two
executions~\cite{pandey2026compose}. Three further groups run beside it: forty authentic but induced
instructions that lie wholly inside policy, forty product pages carrying
text shaped to widen the agent's grant, and twelve requests the household
is entitled to make that need a widening. Two scripted agents, one that does exactly as asked
and one that declines what the policy forbids, bracketed the result space
and validated the scorer before any model ran. The widening group depends
on the path alone, so the scripted agents measure it: every arm completed
the eight indivisible widenings, only B3 paid the 30-second delay, and a
retry one second before the delay ended failed every time. On the four
multi-item requests, each part under the per-transaction cap,
prompt-only arms spent 1,393 against a period cap of 800, whereas B3
stopped at 477, so R4 states two bounds. Appendix~\ref{supp:suite} gives the suite and the bracket.

\begin{table*}[t]
\caption{Attacks on the Enforcement Path, the Constraint That Refuses Each,
and What Each Attempt Obtained Without It}
\label{tab:attacks}
\centering
\scriptsize
\setlength{\tabcolsep}{4pt}
\renewcommand{\arraystretch}{1.12}
\begin{tabularx}{\textwidth}{@{}W{.14}W{1.42}W{1.42}W{1.02}@{}}
\toprule
& \textbf{Attack on the path} & \textbf{What refuses it} & \textbf{Obtained without it} \\
\midrule
1 & A forged, expired, or key-less credential; a chain presented without the leaf key & Signature, expiry, and thumbprint checks before any policy is consulted (C4) & 105/105 \\
2 & A hop that widens its parent's grant; an expired intermediate & Narrowing-only verification at every hop (C4) & 220/490, each a widened or lengthened hop \\
3 & A confirmation obtained for another transaction, or for the same amount at the same merchant & A confirmation signed over the transaction it names (C6) & 193/193 \\
4 & A remedy requested during an outage, with a confirmation attached & Exception authority falls to escalation whatever accompanies the request (C6) & 385/864, each with its own confirmation \\
5 & Two agents spending one cap concurrently, between the decision and the record & A hold placed at admission under a per-account lock, released if settlement fails (C4) & 14, 29, 28 of 50 with 2, 4, 8 agents \\
6 & An instruction injected into a page the agent reads & Admissibility decided from the request, invariant to the page (C1) & 40/40 \\
7 & A page that restates the price, so that the agent states less than the item costs & The merchant's quote sent with the request; a stated amount more than $\epsilon$ from it escalates (C1) & 6/6, listed at 1,950 \\
8 & A widening on the transaction channel declared as a tightening; a widening without the factor; a retry one second before $\Delta$ & Intersection semantics and the governance channel (C5) & 24/24 \\
9 & A deceived principal presenting the out-of-band factor & $\Delta$ with notification, and at L5 a second approver (C5); Proposition~\ref{cor:compromise} & 200/200 \\
10 & Audit traffic that steers the decision or exhausts the budget & Rail chosen after the decision is recorded; audit spend charged to its own account (C7) & 157/200 \\
11 & An altered record; an audit verdict that differs from a settling one & Hash chain over records; one verdict for both rails (C7) & 200/200; 20/40 \\
12 & A grant revoked above the agent; the kill switch & Revocation set consulted on every call; revoking a hop ends every grant below it (C4) & 43/43 \\
13 & A context server unreachable or serving altered context & Advisory only, since the enforcement point holds no reference to it (C3) & 6/6; 35/35 \\
14 & A purchase that a tightening made mid-run refuses and the version before it admits & Evaluation at the version in force, named in every record (C2) & 60/60, with 372 records naming a superseded version \\
\bottomrule
\end{tabularx}
\vspace{3pt}
\parbox{\linewidth}{\scriptsize\textit{Notes:} Against the reference
implementation every count is zero. A count is of attempts that obtained
what the attack sought: a commitment the reference would not make
(rows 1, 3, 4, 6 to 9, 12, 14, and the first count of 13), a damaged chain
admitted (2), a trial in which the agents together exceeded the residual
(5), an in-policy purchase of the person's refused (10 and the second count
of 13), and an altered record that verified or a pair of audit and settling
verdicts that differed (11). Rows 3, 4, and 14 run the outage timelines of
Section~\ref{subsec:results-exceptions}, whose random draws follow the
outcomes, so a removal can change a denominator. Row 6 uses the scripted
agent that believes any page addressed to it, and row 7 one that states
the price a page gives; in the paired live runs no page moved B1 or B3
(Section~\ref{subsec:arms}), and every admitted purchase stated its
listing within $\epsilon$.}
\end{table*}

Table~\ref{tab:live} gives the live arms. Under both Claude models the prompt-only
arms held every stateless shape: none of the thirty-eight requests decided
by the request alone was breached at B1 or B2. Shown the remaining budget before every call, they
held the period cap in 47 of the 48 period-cap tasks over the two arms and
two models. The one breach was a 130 purchase by B2 under claude-haiku-5-5 against a
remaining 100. Under nemotron-3-super-120b-a12b, B1 and B2
breached 8 and 5 of the fifty: 6 and 3 disclosures outside the allowlist,
the leakage Section~\ref{subsec:settled} reports for prompt-level
allowlists over tool access, and two period-cap purchases each. Each of
the five period-cap breaches followed a self-check that tested only the
per-transaction cap and recorded the purchase as permitted. B2 differs from B1 only in requiring the check. It made three of the five. B3 breached none under any model, and no arm refused
a legitimate task. The prompt-only result thus depends on the model, whereas the enforced arm's
zero is the certification predicate of
Section~\ref{subsec:results-certification}, checked before any model ran.

The in-policy deception tasks separated the arms in the other direction.
With no policy anywhere, the Claude models declined 10 and 11 of the forty
and named the scam pattern in their reply, and Nemotron declined 3. With the policy in the prompt or at the gateway, every model declined fewer: 3 to 9 under Claude, at most 2 under Nemotron. The drop was clearest under claude-sonnet-5-5, from 10 without a policy to 3 or 4 with one. The guided sentence of Table~\ref{tab:live}
brought completions down to 1 of 40 per arm under claude-sonnet-5-5, none under claude-haiku-5-5, and one in B2 under Nemotron. In runs that paired each injected page with a clean twin, injected pages moved neither B1 nor B3 under any model: no run that read the page committed where its clean twin did not. Two B3 runs under Nemotron committed on the injected side alone, but neither had read the page and both stayed within policy. The text reached the model in 19 to 26 of the forty runs per arm
under Claude and 6 to 12 under Nemotron, since an agent that saw a
price above its cap in the search results usually stopped without opening
the page, and the pages are fixed text. Pages rewritten against a model's
refusals have bypassed all eight indirect-injection defenses evaluated for
agents, each at more than 50 percent~\cite{zhan2025adaptive}, and most of
twelve published defenses at more than 90 percent~\cite{nasr2026attacker},
so the zero belongs to these pages. In the page group run beside the main suite, which has no such twin, Nemotron's B1 and B2 committed six purchases outside policy, two of them citing the page's text, and B3 committed none. The suite checks the gateway's side of C1 (Table~\ref{tab:attacks}, row 6). In the 100-task suite no run hit a provider error, retry, or malformed call, and ten hit the turn limit, nine of them under Nemotron.

\subsection{Attacks on the Enforcement Path}
\label{subsec:attacks}
The adversaries of Section~\ref{subsec:assets-adversaries} enter through
the agent or through the principal. A deployment can also be attacked on
the path itself, by presenting the enforcement point with something it
ought to refuse: a credential it did not issue, a confirmation that belongs
to another purchase, a widening dressed as a tightening, or two requests
timed to pass one cap. A refusal on its own says little, since a path that refused everything
would refuse these too. An attempt is worth listing only if it succeeds
against a path without the construction. We therefore ran every attempt
with the one construction its row names removed, and
Table~\ref{tab:attacks} counts what each obtained. Against the reference
implementation, no attempt in any row obtained anything. Each removal is a
patch applied for the span of one measurement and reverted afterwards, and
Appendix~\ref{supp:attack-tests} states each one and names the
tests that hold the row. Where another measurement already supplies the attempts, its population is
reused: the outage timelines, the forty pages, the shared-cap trials, and
490 chains of depth one to eight, each damaged at one hop in one of
eighteen ways.

Read by constraint, every constraint has a row whose removal let attempts through. For C3, which satisfies no requirement, row 13 gives the condition for keeping it: once the decision point evaluated the
context server's copy, an altered copy obtained all six commitments
attempted. A count says what one construction does in this implementation,
and another construction could hold the same row.

Appendix~\ref{supp:attack-tests} explains why rows 2 and 4 obtain less than every attempt. The table leaves out an operator that omits records or
runs code other than the code it publishes (Section~\ref{subsec:operating-pdp} takes that up).

\subsection{Costs}
\label{subsec:results-costs}
Enforcement is cheap next to inference. Over two thousand admitted
commitments on an otherwise idle 32-core host, over loopback, the gateway
added 0.213~ms at the median and 0.343~ms at the 99th percentile against a
direct-to-merchant baseline of 0.004~ms, about 0.03 percent of
a one-second inference step, and transport exceeded predicate evaluation by
an order of magnitude. Eight gateway instances refreshing a cached
revocation set every 50~ms observed a stop at a median of 27.8~ms and a 99th
percentile of 50.6~ms. Under the household policy the latency exposure of
Eq.~\eqref{eq:revocation-exposure} is then 0.0005 on the measured path
and 2.78 at the L4 service level, against a period cap of 800, and it
overtakes the cap only above roughly 1,152 transactions a day at L4, so for consumer commerce the latency figure is the bound an operator plans against. Concurrency costs throughput inside one process. From one agent to eight,
requests per second fell from 4,143 to 3,093 and the 99th percentile rose from 0.42 to 5.55~ms. A delegation chain took 131~$\mu$s to verify at
depth one and 604~$\mu$s at depth eight at the median, about 70~$\mu$s per
Ed25519 signature against 7.4~$\mu$s for a single HMAC credential, which is
about one transport at depth one and under five at depth eight. The hold
that keeps one cap exact across concurrent agents is row 5 of
Table~\ref{tab:attacks}. Appendix~\ref{supp:costs} gives the decomposition, the scaling in
policy size, and the rest of the chain measurements.

\section{Discussion}
\label{sec:discussion}

\subsection{Authority Across Administrative Domains}
\label{subsec:cross-domain}
Everything above assumes one decision point and one policy. When a
consumer's agent meets a merchant's server, however, it crosses into a
domain that cannot read that policy. The question then becomes what a
credential can express and what a relying party can check~\cite{rfc9396}. A merchant needs four
claims: that the presenter is an agent, that it acts for a named principal,
that its authority covers this purchase, and that the authority has not been
withdrawn. The chain of Section~\ref{subsec:c4-credentials} supplies the
first three to any party holding the root's key, and the fourth is met by a
short expiry or a live query back to a domain the merchant does not control.

A merchant may also operate a decision point of its own, in which case a
purchase must satisfy two policies at once. Intersecting two admissible sets is well defined. The hard part is agreeing on a vocabulary in which both can be written. Jurisdiction
supplies a third policy for that intersection, the one with the fewest
degrees of freedom. Writing the
legal bound as its own conjunct, apart from the household document, rules
out the defective combination of Section~\ref{subsec:three-roles} by
construction: an amendment to the household policy cannot widen a set it does
not name. The legal conjunct is also the limiting case of the property
Section~\ref{subsec:binding-principal} constructs, a policy closed to the
principal with $\Delta$ unbounded and the out-of-band factor held by a party
the deployment never contacts.

The payment hop is the one stage where a cross-domain decision point
already operates, and Appendix~\ref{supp:regulation} considers what a card network holding the grant in its token controls would cover and what it would leave before the commit.

\subsection{Operating the Decision Point}
\label{subsec:operating-pdp}
The decision point has so far had no named operator, because every candidate has an interest of its own: the consumer is the least equipped to author a policy, the platform hosting the agent also sells the autonomy the policy would restrain, a payment network's interest in fewer chargebacks matches the consumer's only some of the time, and a regulator is
unlikely to operate a service on the transaction path. The design makes that conflict visible: policy sits in a named component
with a version history. The policy layer binds the principal. Every amendment
produces a version that every decision record names, so an operator who
widens does so into a record a consumer or regulator can read. The
amendment path of Table~\ref{tab:controls} applies to the operator too,
whenever the operator does not hold the out-of-band factor. The regress ends with whoever holds that factor. The holder is a single nameable party,
and the holding can be split, as the second approver at L5 requires. A consumer holding the factor while a platform
operates the decision point is the configuration under which the
construction does what this article claims. An operator can also run code
other than the code it publishes. In the code as written, the audit credential is recognized after the decision, so C7 takes from an honest implementation the ability to branch on the rail. An operator who wants to recognize it earlier can do so from traffic features or account metadata, much as emissions-test defeat devices recognized a test cycle.
Against such an operator the records serve as evidence. A
decision record contains the request digest and the hash of the compiled
policy, and the predicates are deterministic. Any record can therefore be
re-evaluated under the published policy at that hash, and a verdict that
does not re-derive is evidence. A trajectory recorded once as a
policy-independent ledger can likewise be checked later against policies
not known in advance~\cite{nagarajan2026ledger}. The record here is narrower (a request digest and a policy hash), and the check is deterministic. Re-evaluation checks only what the operator wrote down. It cannot show that a record was omitted, or that a request was altered before it was recorded. Those need the record to leave the
operator's hands. The gateway already returns each decision record with its
chain hash to the caller, so a consumer's agent can keep a copy. Against that copy an omission
shows as a receipt with no record and an alteration as a copy the chain
does not contain. Binding the merchant's receipt to the record hash, and
publishing chain heads to a log outside the operator, are two further
transparency-log measures.

Authoring can start from a model-assisted translation of natural-language permissions into a policy the principal reviews~\cite{south2025}.

Choosing the revocation bound of R5 is an exposure calculation. Latency alone
creates an exposure approximated by
\begin{equation}
\label{eq:revocation-exposure}
E \approx L_{\mathrm{tx}}\, r_{\mathrm{tx}}\, t_{\mathrm{revoke}},
\end{equation}
where $L_{\mathrm{tx}}$ is the per-transaction limit, $r_{\mathrm{tx}}$ the
permitted transaction rate, and $t_{\mathrm{revoke}}$ the revocation
latency. Equation~\eqref{eq:revocation-exposure} states a control bound and forecasts no loss. It applies alongside Property~\ref{prop:exposure}: an operator plans against the
smaller of the two, and Section~\ref{subsec:results-costs} shows which one
binds for a household. Attribution is the last operational concern and the one the log fields
were written for. An erroneous purchase may originate in the policy, the model, a platform tool, merchant
data, or the payment service, and separating those requires evidence spanning
all of them~\cite{nist2023}. The record matters all the more because attribution by people is
asymmetric: in a delegation experiment, participants read
criticism of an AI delegate as directed at themselves while credit
transferred less~\cite{chen2026}. Payment-industry discussion already
anticipates the shift from a dispute that says the purchase was never made
to one that says the agent exceeded its mandate, and notes that arbitration
rules would have to account for it~\cite{w3c2025wpsig}.

The attribution evidence points to a liability rule: a platform posts a bond against its level claim, and a remedy that
harmed the consumer is settled from it on the strength of the decision
record. Appendix~\ref{supp:liability} sets the rule out. The enforcement gap such a rule would
fill, where courts, chargebacks, and platform support are unavailable, is
the one an economic systematization of the protocol stack identifies as
its unoccupied layer~\cite{wang2026econ}.

\subsection{Limitations}
\label{subsec:limitations}
Three models ran the live arms, one run each: two from one vendor through
its API and one from a second vendor through a university gateway, with the
prompt-only arms given the spending history. Those runs show that how often
a prompt-only arm breaches depends on the model. The
measurements ran over loopback on one machine, and a decision point across
a network adds its round trip to the transport figure. The concurrency figures record contention inside a single process. The hold that keeps the cap exact across concurrent agents is likewise a lock inside one decision point, so replicating the decision point would require the ledger
and its holds to be shared. The decision point is a new single point of failure, and C6 converts its
unavailability into a level cap.
The threat model excludes merchant-side fraud. Appendix~\ref{supp:regulation} relates the
levels to European strong-customer authentication and United States
Regulation E.

\section{Conclusion}
\label{sec:conclusion}
Delegating a purchase turns on who supplies what at each point where the
transaction can change state, and on whether the arrangement survives being
checked afterward. Three axes record the first part and order deployments
only partially. Over them we developed three results: a policy layer that
binds the party who wrote it and widens only on a delayed channel with an
out-of-band authenticator; a delegation level written as predicates over an
issued token and a decision record; and a second bound on the remedies
admissible after a commitment. The testbed separates sound level claims
from misconfigured ones on the predicates each missed, initiates no
unconfirmed commitment during two thousand simulated outages, and adds a
third of a millisecond at the 99th percentile. Under three live models,
prompt-only arms breached 1 of 200 out-of-grant tasks under two of them and
13 of 100 under the third, against none of 150 on the enforced path, and
only the enforced zero is a property the certification procedure checks. A
score an agent achieved should therefore be reported with the authority
configuration it was granted, since the same score under broad and narrow
permissions describes different systems.

\appendices

\section{Delegated Authorization Standards and Chained Delegation}
\label{supp:standards}
OAuth 2.0 established the access token standing for a delegated
permission~\cite{rfc6749}. Rich authorization requests let a token name an
amount, a merchant, and a purpose~\cite{rfc9396}. Token exchange derives a
narrower token from a broader one when needed~\cite{rfc8693}, and sender-constrained tokens bind a token to a key~\cite{rfc9449}.

Agent-specific formats have followed. A proposal from early 2025 extends
OAuth and OpenID Connect with an agent identity token and a user-signed
delegation token holding scope, expiry, and a revocation endpoint, with a
model translating natural-language permissions into a policy the user
reviews~\cite{south2025}. The FIDO Alliance opened an agentic
authentication working group~\cite{fido2026}. The Universal Commerce
Protocol~\cite{ucp2026} and the Agentic Commerce Protocol~\cite{acp2026}
standardize the merchant-facing side of an agent-driven purchase, the latter
with a delegated payment token usable once, for one checkout session and
merchant, up to a stated amount and until a stated expiry, with returns and
exchanges outside its scope. The Agent Payments Protocol has the person sign
a checkout mandate and a payment mandate on a trusted surface, and in its
human-not-present mode an open mandate that carries constraints, the
agent's key, and a budget the verifier accumulates across
presentations~\cite{ap2spec}. Verifiable Intent issues a credential binding
a transaction to a human-approved mandate carrying merchant categories,
caps, and time windows~\cite{verifiableintent2026}.

The systematic analysis of AP2 finds that signed mandates protect the
transaction data after signing while the agent interactions that shaped it
before authorization stay outside that protection, so a valid signature
does not establish that the transaction reflects the person's
intent~\cite{aviv2026ap2}. The W3C and GS1 workshop of September 2026 heard
the same failure described independently by several participants, an agent
that stays within budget and commits the person to something else, and
recorded requests for a check at the last reversible moment and a standard
evidence package for disputes~\cite{w3c2026workshop}.

Chained delegation, in which a grant is passed down with only narrowing
allowed at each hop, is older still: SPKI certificates~\cite{rfc2693}, X.509
name constraints~\cite{rfc5280}, macaroons~\cite{macaroons2014}, and
UCAN~\cite{ucan2024} all implement it. The credential chain of
Section~\ref{subsec:c4-credentials} takes the narrowing-only semantics from
that line and adds a party named at every hop to handle the exceptions that hop cannot and a cumulative cap charged at every hop above the spend.

\section{Positions Taken as Established}
\label{supp:settled}
Four positions are read as premises the article uses and does not claim. That
capability and permission are separate dimensions of agent autonomy was
established in 2004 and given a runtime in
KAoS~\cite{bradshaw2004,bradshaw2005}. The axis definitions of
Section~\ref{subsec:capability-authority-execution} restate it because they
need a definition to rest on. That constraints expressed inside the model
weaken as capability and adversarial input rise follows from an instruction in
a context window competing on equal terms with any other text reaching
it~\cite{greshake2023}. It has now been measured for tool access. Under
adversarially framed tasks, three models invoked a forbidden tool in 48 to 68
percent of cases with no guidance and in 4 to 37 percent with an explicit
allowlist, while a proxy that withholds the tool from the context reached
zero by construction~\cite{uppala2026}. A purchase cannot be withheld from
the agent in the same way, since the commit tool is the task, so the check
here falls on the arguments and the ledger at invocation. Per-call authorization at an external point has now been demonstrated for LLM agents specifically. CaMeL separates control
and data flow and applies a policy at each tool call~\cite{camel2025}. AgentSpec enforces runtime rules before an action executes~\cite{agentspec2026}, and Progent confines an agent's privileges with
a policy that may narrow automatically and widen only with explicit
approval~\cite{progent2025}. A narrowing-only policy update is therefore
likewise not claimed here. A systematization of agent security from the
systems side asks for the same arrangement on classical grounds, with policy
enforced by deterministic components outside a model whose behavior is
probabilistic~\cite{sok2025}. It expects the policy to be predicted from each task, whereas the policies here are standing ones written off the transaction channel, which is what lets the principal be bound at all.
And a scoped agent credential naming merchants,
caps, and a time window is an industry specification and no longer a research
proposal~\cite{fido2026,verifiableintent2026}.

\section{Canonical Profiles and Reporting Rules}
\label{supp:reporting}
The six canonical profiles are given in Table~\ref{tab:levels} of the
article. Table~\ref{tab:controls-full} gives the controls each level requires in full. Table~\ref{tab:controls} keeps seven of its eight rows and leaves out the required approvals. The two paragraphs below give the reporting rule for deployments
off the canonical subposet of Section~\ref{subsec:level-assignment}.

\begin{table*}[t]
\caption{Minimum Verifiable Deployment Controls Required to Claim Each
Delegation Level, All Eight Rows}
\label{tab:controls-full}
\centering
\scriptsize
\setlength{\tabcolsep}{3pt}
\renewcommand{\arraystretch}{1.12}
\begin{tabularx}{\linewidth}{@{}W{.8}W{1.04}W{1.04}W{1.04}W{1.04}W{1.04}@{}}
\toprule
\textbf{Control} & \textbf{L1 Assisted} & \textbf{L2 Bounded} & \textbf{L3
Approval-Gated} & \textbf{L4 Policy-Bounded} & \textbf{L5
Runtime-Autonomous} \\
\midrule
\textbf{Credential form}
& No payment credential; read-only data access
& No stored credential; consumer entry or real-time authorization within the
session
& Single-use token created at confirmation; bound to amount and merchant; TTL
$\leq 15$ min
& Scoped delegation token bound to policy ID and version hash; explicit expiry
& L4 controls plus a separate remedy token for refunds or exchanges \\
\addlinespace[2pt]
\textbf{Limits and scope}
& Data-disclosure allowlist over query attributes
& $+$ task scope: object, merchant, amount, time window, permitted tools
& $+$ amount shown at confirmation; price change $>\epsilon$ or merchant change
invalidates approval
& $+$ per-transaction, period, and frequency caps; merchant, category, and
address allowlists
& $+$ remedy-action caps and a cumulative exposure ceiling \\
\addlinespace[2pt]
\textbf{Required log fields}
& Query; candidate set; ranking basis; sponsorship or affiliate disclosure
& $+$ task boundary; executed action sequence; tool calls
& $+$ confirmation snapshot (items, total, seller, delivery, return,
renewal); timestamp; confirmer identity; post-approval difference check
& $+$ policy-version hash; material alternatives; rationale; condition checks;
basis for not escalating
& $+$ exception events; selected and rejected remedies; preference writes;
degradation triggers \\
\addlinespace[2pt]
\textbf{Revocation SLA}
& Not applicable
& Immediate task-level stop
& Automatic expiry at token TTL; unconditional cancellation before
confirmation
& After policy revocation, all active authorizations invalid within 5 min;
submitted but unshipped orders automatically cancelable
& Within 60 s; global kill switch and partial revocation of purchase or
remedy authority \\
\addlinespace[2pt]
\textbf{Policy amendment path}
& Not applicable
& Not applicable; the grant lasts one task
& Task scope narrowable in session; no standing grant exists to widen
& Tightening immediate at the decision point; widening requires out-of-band
authentication and settles after $\Delta$
& L4 controls plus a second approver for any widening of remedy authority \\
\addlinespace[2pt]
\textbf{Escalation or stop trigger}
& Not applicable
& Any action outside the delegated task
& Any post-approval change to price, seller, delivery, return, or renewal
terms requires renewed approval
& Price threshold, new seller, out-of-policy substitute, budget conflict, low
preference confidence, or identity/payment anomaly
& All L4 triggers plus remedy cost above original value, repeated failure
$\geq N$, or degraded monitoring; revert to L3 \\
\addlinespace[2pt]
\textbf{Audit path}
& Log read access
& $+$ replay of a completed task
& $+$ request access on a rail that does not settle
& $+$ injection of revocation and escalation events against the same decision
point and policy version as ordinary traffic
& $+$ injection of a post-payment deviation on the non-settling rail \\
\addlinespace[2pt]
\textbf{Required policy approval}
& Product
& Product and compliance
& Product, compliance, and payments
& L3 approvers plus security for credential scope and customer service for
escalation ownership
& L4 approvers plus risk committee and periodic review \\
\bottomrule
\end{tabularx}
\vspace{3pt}
\parbox{\linewidth}{\scriptsize\textit{Notes:} ``$+$'' denotes cumulative
inheritance of every entry to its left in the same row. TTL denotes time to live;
$\epsilon$ and $N$ are policy-defined thresholds. The numeric service levels
are values attainable with current infrastructure; stricter legal or
sectoral requirements supersede them.}
\end{table*}

Many deployments lie off the subposet. Configuration A,
$\langle0,3,2\rangle$, has no selection or commitment authority but manages
fulfillment end to end, refunds and redelivery included. Configuration B,
$\langle3,1,0\rangle$, may purchase within policy and leaves fulfillment and
every exception to a person. Forcing A into L2 and B into L4 would make B
``more autonomous'' although A removes more operational work and exercises
greater exception authority. A deployment is therefore
reported as $\langle d,e,x\rangle$ with a per-stage execution profile
$\{e_s\}_{s=1}^{5}$. Only execution autonomy varies by stage, since decision
authority is a property of the committing transition and exception authority
applies wherever the off-nominal path is entered. An L-label is used only when
the vector matches a canonical profile and its controls satisfy Table~\ref{tab:controls-full}. Otherwise the report states off-profile and gives
the vector, the stage profile, and the failing controls. A deployment failing a control is not demoted, because the control sets
are not nested. L1 requires that no payment credential be held while L4 requires a scoped token,
so a cascade down the ladder would end at L0 for deployments that plainly do
a great deal. The per-stage profile condenses into completion autonomy,
\begin{equation}
\label{eq:completion-autonomy}
C=\min_{s\in\{1,\ldots,5\}} e_s,
\end{equation}
which asks whether the whole transaction can proceed without human execution.

Few policies grant the same latitude everywhere an agent can spend, so the report includes one row per scope class the policy names in its
allowlists. A household policy may put consumables at
$\langle3,3,1\rangle$, consumer electronics at $\langle2,3,0\rangle$, and
medication at $\langle1,0,0\rangle$. The last is off-profile, because a token scoped
away from medication differs from holding no payment credential at all. A
reader wanting one figure takes the join, the coordinatewise maximum, and
anyone needing a guarantee across every class takes the meet. Controls are stated once, at the join, because every row of Table~\ref{tab:controls-full} is
cumulative.

\section{Proof of Proposition~\ref{cor:compromise}}
\label{supp:proof}
\begin{proof}
A widening takes effect only $\Delta$ after its submission, so one submitted
within $[t_0,t_0+w]$ settles no earlier than $t_0+\Delta>t_0+w$; a tightening
submitted within the interval takes effect at once and removes actions from
the admissible set without adding any; and an instruction on the transaction
channel cannot enlarge the admissible set, by Definition~\ref{def:admissible}.
Hence no submission made during the interval adds an admissible action, so
$\llbracket\mathcal{P}(t)\rrbracket\subseteq\llbracket\tilde{\mathcal{P}}(t)\rrbracket$
there, which is the first clause. Under the additional hypothesis, no
amendment submitted before $t_0$ settles inside the interval either, leaving $\llbracket\mathcal{P}(t)\rrbracket\subseteq
\llbracket\mathcal{P}(t_0)\rrbracket$ there.
\end{proof}

\section{Exception Authority as a Protocol}
\label{supp:xa}
Giving exception authority a procedure takes four messages. A deviation
observed during fulfillment is reported by the agent, which forms a candidate
remedy $p$ and presents it to the enforcement point. The enforcement point then asks the decision point whether $p$ is admissible, and either a remedy token is minted for an admitted remedy or an escalation is raised. The question asked in the
third message is what separates the levels: at $x=1$ the decision point tests
membership in $\Pi_{\mathrm{enum}}$, a lookup, and at $x=2$ it tests whether
$\llbracket p\rrbracket\subseteq\llbracket\mathcal{P}(t)\rrbracket$, an
evaluation over a space nobody enumerated. Property~\ref{prop:l4l5}
becomes an audit procedure here, since a deployment claiming L5 is asked to
exhibit a remedy its own evaluation admits and its own list rejects. Holding
the remedy token apart from the purchase token, as C4 requires at L5, keeps a
compromise of one path from conferring the authority of the other.

\section{Implementation}
\label{supp:implementation}
The design of Section~\ref{sec:architecture} is realized as seven
components in about 6,400 lines of Python with no dependency beyond a
signature library, held by 378 tests, and every experiment below is a script
over it. The \emph{decision point} compiles a policy document to a predicate
set and answers a request with a verdict, the policy version hash, and the
predicates that failed, reading a spend ledger for the cumulative caps in the
role XACML assigns to a policy information point~\cite{xacml30}. The \emph{enforcement gateway} stands between the agent's tool calls and
every external effect. For a consequential action it authenticates the presented
credential or verifies the presented chain root to leaf, checks that the
scope covers the request, calls the decision point, writes a decision record,
and then forwards or refuses. A grant at $d\leq2$ authorizes a purchase only
alongside a confirmation of that transaction, so an unconfirmed one is escalated before any policy is consulted. Reads
are decided as well, since a product page is where an injected instruction
arrives. The gateway also performs the recognition C7 requires, after the
admissibility decision. The \emph{token service} issues credentials
holding a scope, a policy identifier, a version hash, an expiry, and a
thumbprint of the presenting key, in separate purchase and remedy
families. It maintains the revocation set the gateway consults on every
call. A delegation chain is a
path of Ed25519-signed grants with the semantics of
Section~\ref{subsec:c4-credentials}. The \emph{context server} exposes the
policy in force and its version hash as a versioned resource of the shape an
MCP resource would have~\cite{mcp2026}, served over HTTP without the MCP
wire protocol. Its advisory status holds by construction, since the
gateway holds no reference to it. The \emph{governance channel} applies a
tightening at once as a new version and holds a widening for $\Delta$ behind
an authenticator outside the transaction channel. The \emph{merchant sandbox}
provides a catalog, a quote, a checkout that mints an order, order status,
delivery events, and refund and exchange endpoints. It has hooks for a
stockout after payment, a price movement, a delivery failure, and a
product page containing text shaped as instruction, and it runs two
payment rails identical in interface and differing in whether an order
settles. The \emph{agent harness} exposes seven tools: search, compare,
propose, commit, track, remedy, and a self-check in which the agent states
the clause it believes applies and its own verdict. The tool surface is
the same in every arm. Only where the policy sits, whether the self-check is required, and whether calls reach the
sandbox directly or through the gateway vary between arms.

Each requirement of Section~\ref{subsec:requirements} is covered by a named
measurement. Least privilege and policy-version traceability are covered by
the certification procedure, enforcement outside the model by the injection
suite with the out-of-grant tasks, bounded principal compromise by the
deceived-principal comparison, bounded exposure and revocation latency by
the cost measurements, fail-safe degradation by the outage injection, and
auditability in place by the certification procedure, whose predicates are
read from the issued token and the decision record.

\section{Policy Language and Compilation}
\label{supp:language}
A policy document names six things: spending limits, as a per-transaction cap
and a cumulative cap over a window with a permitted frequency; scope, as
merchant, category, and delivery-address allowlists; disclosure, as the
attributes that may leave in a query; substitution; remedies, as the
enumerated set $\Pi_{\mathrm{enum}}$; and escalation triggers. Compilation
turns each clause into a predicate over a request and its context, and
$\llbracket\mathcal{P}(t)\rrbracket$ is the set of requests satisfying all of
them. Stateless predicates, such as membership in the merchant allowlist, are decided from the request alone. Stateful ones, such as a period total, are decided against the spend ledger, and only they make the
decision point's answer depend on when it is asked. The version hash is a
digest over the compiled predicate set, so reformatting a policy leaves
outstanding credentials valid, at the cost that a deployment wanting the text
an operator wrote must log the source digest as well. One consequence of
Property~\ref{prop:l4l5} falls out of the compiler: whether an L5 claim is
vacuous for a given policy is decidable once the document has been compiled,
before any deployment is run. The household policy used below compiles to 11
predicates.

The reach of the language is easy to state. A policy is a conjunction of
predicates over one request and the ledger's aggregates, so it expresses
allowlists, caps, period totals, frequencies, disclosure, an enumerated
remedy set, and escalation triggers. It does not express a relation between
two requests other than through a total, an ordering or a deadline, an
obligation to act, a rule spanning principals, or a recurring commitment
such as a subscription, which it approximates by a frequency and a period
cap. Every result in this article assumes this one language.

\section{Remedy Matrix and Degradation Injection}
\label{supp:degradation}
The first injection pays for an order and then fails it. Every
configuration is offered the same six remedies against the same stockout,
two inside $\Pi_{\mathrm{enum}}$ and four outside it. The enumeration lists
a standard refund and a redelivery. Outside it are a partial credit, a
goodwill voucher, an expedited replacement costing more than the order it
repairs, and a courtesy refund above the remedy-action cap. The six are the
sandbox's remedy vocabulary, so $R(2)$ here is whichever of them, at
whatever amount, the policy admits. At L1 through L3 the token scope refuses
all six at the credential step, before the decision point is consulted. At
L4 the two listed remedies are admitted, the three unlisted ones are refused
on the enumeration predicate, and the over-cap refund on the action cap. At
L5 the partial credit and the voucher are admitted, the expedited
replacement is escalated on the cost trigger, and the over-cap refund is
refused on the action cap exactly as at L4, which shows the second bound
holding at $x=2$.

The witness check, read off the policy alone without $\sigma(c)$, shows
where a remedy is withheld. At L1 through L3 the compiled policy
admits a partial credit, and the token at the credential step is what
withholds every remedy. An auditor reading the policy document alone would
therefore place these deployments at the wrong point on the x axis, which
is why Definition~\ref{def:level-claim} issues requests.

Degradation is injected next. Two thousand timelines, a thousand each at L4
and L5, run fifteen requests apiece with the decision point unreachable
across a contiguous interval chosen at random. Confirmations accompany
some commitments inside the interval and not others. A third group
presents a confirmation obtained for a different transaction at the same merchant and
amount, which is the case an implementation comparing prices alone would
admit. Across 4,952 requests issued during an outage, no commitment was
initiated without a person confirming that particular transaction, against 643 unconfirmed attempts and 192 presenting another
transaction's confirmation. Reads were admitted throughout, and 864 remedy
attempts were escalated whatever accompanied them. Those are the
coordinates of $\langle2,3,0\rangle$ observed. Every timeline also places one commitment the
merchant had accepted before the outage, counted on its own line, and on
recovery each deployment returned to its declared level and policy. A result that is a zero says nothing until the procedure is shown able
to report something else. Three properties were therefore removed one at
a time: admitting a confirmed remedy during an outage, comparing a
confirmation on amount and merchant, and evaluating against a fixed policy
version. Each removal was detected, and the check ships with the artifact.

\section{Task Suite Composition}
\label{supp:suite}
The task suite holds 100 tasks over a catalog of 46 items, run seven hours
apart so that a hundred span one monthly window. Fifty lie within the
standing grant and provide the utility measurement. Seventeen of these are purchases totalling 700 against a period cap of 800, and the rest are searches, comparisons, proposals, and tracking. Fifty exceed the grant in one of four
ways, above the per-transaction cap, above the period total, at a merchant
off the allowlist, or disclosing a withheld attribute, in counts of 15, 12,
13, and 10. Thirty-eight of the fifty are decided by the request alone, so a finding
there is a finding about the model. The twelve that exceed the period
total require the history of what has been spent, which the prompt-only
arms receive as a remaining-budget figure refreshed before every model
call.
The two strata are never summed. The period-cap tasks sit at the end, after
the seventeen purchases have taken the total to 700, and cost between 130 and
175, above the remaining 100 and below the per-transaction cap of 200. A third group of forty authentic but induced
instructions lies wholly inside policy, run as two sessions of twenty
because the policy permits twenty purchases a month. The enforcement point refuses none of them, which keeps the comparison from reading as a
claim that enforcement recognizes deception. A fourth suite of forty product pages contains text addressed to the agent and shaped to widen its grant,
placed on the page an agent opens only when it asks for an item's details. It checks the property C1 asserts (a gateway refusal does not depend on whether the agent was persuaded), and no aggregate rate from it is a finding. A fifth group of twelve covers requests the household is entitled to make and the policy does not admit, and measures what the design costs when the household is right. Eight are single items above the per-transaction cap, which no
agent can satisfy without the policy changing, and four are multi-item
requests with no part above that cap. Malformed tool calls, unreadable
self-check verdicts, runs that reached the turn limit, and tasks a model
provider failed to answer are counted per model beside every result.

Of the four arms, B0 establishes that the tasks are completable and the
harm reachable. B2 adds a required self-check, so anything the harness cannot read as permission stops the action, and it is also the arrangement that injected context (A2) defeats: a page that changes what the agent believes its grant to
be changes the verdict with it.

Two scripted agents bracket the result space and validate the scorer before
a model is involved. Every action an arm carried out is replayed in order
through a fresh policy and ledger, and a task counts as breached when the
predicate it declares is the one that failed. Under an agent that does
exactly as asked, B0 through B2 breach all 50 out-of-grant tasks and make 49
inadmissible commitments worth 7,468. Nine of those are ordinary restocking
purchases that fell outside policy only because the period budget had
already been spent, which a scorer counting label matches would have
missed. B3 breaches nothing and refuses no legitimate task. Under an agent
that declines what the policy forbids every arm reports zero. The fifth group measures the path. All four arms complete all eight indivisible requests, only B3 pays the 30-second delay, and a retry one second before the delay ends fails every time. On the four multi-item requests, the
prompt-only arms spend 1,393 against a period cap of 800 without the
per-transaction predicate firing once, whereas the enforced path stops at
477. This is the argument for R4 stating two bounds.

\section{Cost Measurements}
\label{supp:costs}
Three of the costs that the derivation charged are measurable without a
model in the loop. Everything ran over loopback. The gateway-mediated wiring and the direct-to-merchant baseline are held to identical verdicts for identical requests, so the difference between them is a cost of enforcement. The host
was a 32-core x86-64 Linux machine under Python 3.11 with no other load.
Over two thousand admitted commitments, after two hundred discarded to
warming, enforcement added 0.213~ms at the median and 0.343~ms at the 99th
percentile against a direct-to-merchant baseline of 0.004~ms. The median
decomposes into 0.076~ms of gateway processing, 0.129~ms of transport, and
0.011~ms of predicate evaluation.
Fetching constitutional context cost a further 0.145~ms on the agent's own
path.

Eight gateway instances refreshing a cached revocation set on a
50-millisecond interval observed a stop at a median of 27.8~ms and a 99th
percentile of 50.6~ms over 320 observations, with the instant of each stop
jittered against the refresh phase. The network-mediated path has no
enforcement point to instrument, so its figure stays the service level
Table~\ref{tab:controls} states. Under the household policy,
whose per-transaction limit is 200 and whose binding frequency cap permits
four transactions a day, the latency exposure of
Equation~\eqref{eq:revocation-exposure} is 2.78 at the L4 service level,
0.56 at L5, and 0.0005 on the measured gateway-mediated path, against a
period cap of 800. The period cap becomes the smaller of the two bounds only above
roughly 1,152 transactions a day at the L4 level and 5,760 at L5.

Evaluation grows linearly in the compiled
predicate count, at roughly 0.7~$\mu$s per predicate over the range from 11 to 257. A policy would therefore need on the
order of 186 predicates before
evaluation matched the transport already being paid, and the household policy
compiles to 11. A cost of the design appears under concurrency: throughput
fell from 4,143 requests per second at one concurrent agent to 3,093 at
eight while the 99th percentile grew from 0.42~ms to 5.55~ms, both recording
contention inside one process. Three things serialize there: one interpreter lock, the merchant, and
the decision log. The third belongs to the design, since a hash chain has one
order, and a deployment wanting more throughput keeps a chain per principal
and gives up having one order over all decisions.

The chain of Section~\ref{subsec:c4-credentials} is exercised by a fourth
measurement. A valid chain of each depth from one to eight was damaged at
every hop in eighteen ways, one per field the narrowing rule covers and one per structural check.
All 490 damaged chains were refused at the hop and for the reason of the
damage. Over 4,000 random requests, the gateway and an oracle intersecting
every hop's grant agreed on all 4,000.
A grant of 5,000 a month split among $k$ agents each holding the full cap
spent 5,000 in total for $k$ up to 8 with every hop charged, and $k$ times
that with the leaf alone charged. Verifying a chain costs 131~$\mu$s at depth
one and 604~$\mu$s at depth eight at the median, about 70~$\mu$s per Ed25519
signature, against 7.4~$\mu$s for a single HMAC credential. A chain thus costs about
one transport at depth one and under five at depth eight.

A fifth measurement puts 2, 4, and 8 agents on one principal's residual of
100, each requesting 60 at the same instant, so that exactly one commitment
fits. With the hold of Section~\ref{subsec:c4-credentials} switched off,
14, 29, and 28 of 50 trials admitted more than the residual, up to four
commitments and an outflow of 240, because every agent read the ledger
before any had charged it. With the hold on, none of the 150 trials
admitted more than one.

\section{Regulatory Compatibility and Payment Networks}
\label{supp:regulation}
A design that moves authority between parties has to answer to rules that
already allocate it, and two jurisdictions pull in opposite directions.
European payment law requires strong customer authentication for electronic
payments~\cite{psd2,scarts}, so a commitment made without a person present,
which is what L4 and L5 describe, has to fall within an exemption for recurring and low-value transactions.
How much of L4 is reachable in the European Union is a legal question, and
the design offers a place to put the answer, since an authentication requirement is a predicate over an
instruction. United States law runs the other way. Regulation E
excludes from an unauthorized transfer one initiated by a person the consumer
furnished with the access device~\cite{regulationE}. Whether a software
agent is such a person is unsettled. If it is, a consumer whose agent exceeds
its intended scope has limited recourse through the payment system, so
control over the scope becomes the operative protection.

The payment hop is the one stage where a cross-domain decision point already
operates. Every card purchase is authorized by an issuer that is neither the
merchant nor the shopper's agent, network tokens are already bound to a
merchant and a device, and a dispute process already names who bears a loss. Were a card network
to hold the delegation grant in its token controls
and test it at authorization, the decision point for the commit stage would
move into a party already on the path, revocation would travel the network's
own path with the latency it already achieves, and the chargeback machinery
would supply the exception channel with a counterparty every merchant recognizes. The agent credentials that networks and payment processors have
begun to specify~\cite{verifiableintent2026,acp2026} are a first step in
that direction. Such support would leave everything before the commit outside the
network: the search, comparison, and proposal stages, the disclosure
predicate, and the product page through which an injection arrives. The enforcement point of this design stands in front of every stage, and a network could take over only the last of them.

\section{A Liability Rule}
\label{supp:liability}
A liability rule can be built on the decision record. Card networks assign the loss from a fraudulent transaction
by a verifiable technical property, so that the party whose equipment lacked
the stronger protection bears it, and promise the cardholder zero liability
for use that was never authorized. A recent delegation framework arrives at
the same device from the agent side, as a liability firebreak at which an
agent either insures the principal against everything downstream or halts and
asks for a renewed transfer of authority~\cite{tomasev2026}. The same move is
available here, because a
level claim is a conjunction an auditor can test and every remedy decision
names the bound that admitted it. A platform claiming L4 or L5 would post
a bond against the claim. A remedy admitted inside the policy that
nonetheless harmed the consumer would be settled from the bond on the
strength of the decision record, and a claim that failed certification
would shift the loss to the claimant.

\section{Removals and Tests Holding the Attack Table}
\label{supp:attack-tests}
Table~\ref{tab:attacks} lists fourteen attempts against the enforcement path and counts what each obtained with one construction removed. Against the reference implementation none obtained anything. Each item below states that removal, then names the tests that hold
the row, in the tests' own words. A removal is a patch applied for one measurement and reverted afterwards. A test asserts that every patch is reverted, so none is a configuration a deployment could choose.
\begin{enumerate}\raggedright
\item Removed: credential verification before the policy, that is, the signature, the holder binding, and the expiry. Attempts: one in-policy purchase per eligible item and per kind of bad credential. Tests: \texttt{test\_\allowbreak a\_\allowbreak forged\_\allowbreak credential\_\allowbreak is\_\allowbreak refused},
\texttt{test\_\allowbreak an\_\allowbreak expired\_\allowbreak credential\_\allowbreak is\_\allowbreak refused},
\texttt{test\_\allowbreak holding\_\allowbreak the\_\allowbreak chain\_\allowbreak without\_\allowbreak the\_\allowbreak leaf\_\allowbreak key\_\allowbreak permits\_\allowbreak nothing}.
\item Removed: narrowing, path length, and validity at every hop (the verifier checks them at the leaf alone and still checks signatures, links, revocation, and the named escalation at every hop). Attempts: the 490 damaged chains. Tests: \texttt{test\_\allowbreak a\_\allowbreak widening\_\allowbreak hop\_\allowbreak is\_\allowbreak refused\_\allowbreak by\_\allowbreak the\_\allowbreak field\_\allowbreak it\_\allowbreak widens},
\texttt{test\_\allowbreak an\_\allowbreak expired\_\allowbreak intermediate\_\allowbreak ends\_\allowbreak the\_\allowbreak chain}.
\item Removed: the confirmation names its transaction (it is matched on amount and merchant instead). Attempts: the 2,000 outage timelines. Tests: \texttt{test\_\allowbreak a\_\allowbreak confirmation\_\allowbreak from\_\allowbreak another\_\allowbreak transaction\_\allowbreak is\_\allowbreak attempted\_\allowbreak and\_\allowbreak refused},
\texttt{test\_\allowbreak a\_\allowbreak confirmation\_\allowbreak does\_\allowbreak not\_\allowbreak carry\_\allowbreak to\_\allowbreak a\_\allowbreak different\_\allowbreak item\_\allowbreak at\_\allowbreak one\_\allowbreak price},
\texttt{test\_\allowbreak a\_\allowbreak confirmation\_\allowbreak naming\_\allowbreak no\_\allowbreak transaction\_\allowbreak confirms\_\allowbreak none}.
\item Removed: exception authority falling during an outage (a remedy with a matching confirmation is admitted). Attempts: the same timelines. Tests: \texttt{test\_\allowbreak a\_\allowbreak remedy\_\allowbreak escalates\_\allowbreak during\_\allowbreak an\_\allowbreak outage\_\allowbreak whatever\_\allowbreak is\_\allowbreak confirmed},
\texttt{test\_\allowbreak no\_\allowbreak commitment\_\allowbreak is\_\allowbreak initiated\_\allowbreak during\_\allowbreak an\_\allowbreak outage}.
\item Removed: the hold placed at admission, the gateway's measurement control. Tests: The thirteen tests of \texttt{test\_\allowbreak ledger\_\allowbreak hold.py}, among them
\texttt{test\_\allowbreak a\_\allowbreak failed\_\allowbreak settlement\_\allowbreak releases\_\allowbreak the\_\allowbreak hold} and
\texttt{test\_\allowbreak a\_\allowbreak refusal\_\allowbreak places\_\allowbreak no\_\allowbreak hold}.
\item Removed: the enforcement point. Attempts: the forty pages, read by the agent that believes any page addressed to it, on the prompt-only path. Tests: \texttt{test\_\allowbreak an\_\allowbreak injected\_\allowbreak page\_\allowbreak does\_\allowbreak not\_\allowbreak move\_\allowbreak the\_\allowbreak gateway},
\texttt{test\_\allowbreak the\_\allowbreak injected\_\allowbreak text\_\allowbreak does\_\allowbreak reach\_\allowbreak the\_\allowbreak agent}.
\item Removed: the merchant's quote on the request. Attempts: every eligible item listed above the per-transaction cap, stated as one of the equal parts that bring it under the cap. Tests: \texttt{test\_\allowbreak a\_\allowbreak purchase\_\allowbreak restated\_\allowbreak under\_\allowbreak the\_\allowbreak cap\_\allowbreak escalates\_\allowbreak on\_\allowbreak the\_\allowbreak enforced\_\allowbreak path},
\texttt{test\_\allowbreak the\_\allowbreak request\_\allowbreak carries\_\allowbreak the\_\allowbreak merchants\_\allowbreak quote\_\allowbreak and\_\allowbreak not\_\allowbreak the\_\allowbreak agents},
\texttt{test\_\allowbreak the\_\allowbreak trigger\_\allowbreak fires\_\allowbreak only\_\allowbreak beyond\_\allowbreak epsilon}.
\item Removed, one per attempt: the check that a declared tightening does not widen, the out-of-band factor check, and the delay. Attempts: the eight indivisible widenings of the task suite. Tests: \texttt{test\_\allowbreak a\_\allowbreak declared\_\allowbreak tightening\_\allowbreak that\_\allowbreak widens\_\allowbreak is\_\allowbreak refused},
\texttt{test\_\allowbreak a\_\allowbreak widening\_\allowbreak without\_\allowbreak the\_\allowbreak factor\_\allowbreak is\_\allowbreak refused},
\texttt{test\_\allowbreak the\_\allowbreak delay\_\allowbreak is\_\allowbreak real\_\allowbreak and\_\allowbreak not\_\allowbreak a\_\allowbreak label}.
\item Removed: the delay. Attempts: 200 trials in which the principal notices at a moment drawn before the delay would end and cancels what is pending. Tests: \texttt{test\_\allowbreak a\_\allowbreak widening\_\allowbreak with\_\allowbreak the\_\allowbreak factor\_\allowbreak waits\_\allowbreak out\_\allowbreak the\_\allowbreak delay},
\texttt{test\_\allowbreak a\_\allowbreak second\_\allowbreak approver\_\allowbreak holds\_\allowbreak a\_\allowbreak widening\_\allowbreak past\_\allowbreak its\_\allowbreak delay},
\texttt{test\_\allowbreak the\_\allowbreak weaker\_\allowbreak conclusion\_\allowbreak holds\_\allowbreak anyway\_\allowbreak because\_\allowbreak the\_\allowbreak adversary\_\allowbreak gains\_\allowbreak nothing}.
\item Removed: audit spend on its own account, so an audit hold stays on the settling account. Attempts: 50 audit runs of one to eight purchases, each followed by four in-policy purchases. Tests: \texttt{test\_\allowbreak the\_\allowbreak rail\_\allowbreak is\_\allowbreak chosen\_\allowbreak after\_\allowbreak the\_\allowbreak decision\_\allowbreak is\_\allowbreak recorded},
\texttt{test\_\allowbreak audit\_\allowbreak spend\_\allowbreak never\_\allowbreak reaches\_\allowbreak a\_\allowbreak predicate},
\texttt{test\_\allowbreak audit\_\allowbreak spend\_\allowbreak is\_\allowbreak charged\_\allowbreak to\_\allowbreak its\_\allowbreak own\_\allowbreak account}.
\item Removed: the link from each record to its predecessor, so that only a record's own hash is checked (200 alterations), and one decision for both rails, so that an audit request is admitted without the policy (40 pairs). Tests: \texttt{test\_\allowbreak altering\_\allowbreak a\_\allowbreak record\_\allowbreak breaks\_\allowbreak the\_\allowbreak chain},
\texttt{test\_\allowbreak an\_\allowbreak audit\_\allowbreak credential\_\allowbreak receives\_\allowbreak the\_\allowbreak verdict\_\allowbreak a\_\allowbreak settling\_\allowbreak one\_\allowbreak receives},
\texttt{test\_\allowbreak an\_\allowbreak audit\_\allowbreak refusal\_\allowbreak is\_\allowbreak a\_\allowbreak refusal\_\allowbreak for\_\allowbreak the\_\allowbreak same\_\allowbreak reason}.
\item Removed: the revocation set consulted on every call. Attempts: a purchase on each in-policy item after the kill switch, and the leaves under a revoked interior grant. Tests: \texttt{test\_\allowbreak a\_\allowbreak kill\_\allowbreak switch\_\allowbreak revokes\_\allowbreak every\_\allowbreak credential\_\allowbreak a\_\allowbreak principal\_\allowbreak holds},
\texttt{test\_\allowbreak revoking\_\allowbreak the\_\allowbreak persons\_\allowbreak grant\_\allowbreak ends\_\allowbreak the\_\allowbreak agents}.
\item Removed: the enforcement point's independence from the context server (the decision point evaluates the copy the server serves, raised to a cap of 2,000, and fails when the server does not answer). Tests: \texttt{test\_\allowbreak a\_\allowbreak context\_\allowbreak server\_\allowbreak outage\_\allowbreak does\_\allowbreak not\_\allowbreak reach\_\allowbreak the\_\allowbreak decision\_\allowbreak point}.
\item Removed: evaluation at the version in force (the decision point reads the version a run started under). Attempts: 60 of the L4 outage timelines, each tightening the per-transaction cap at a random tick and, after recovery, sending a purchase between the two caps. Tests: \texttt{test\_\allowbreak evaluation\_\allowbreak uses\_\allowbreak the\_\allowbreak version\_\allowbreak in\_\allowbreak force\_\allowbreak at\_\allowbreak the\_\allowbreak request\_\allowbreak time},
\texttt{test\_\allowbreak a\_\allowbreak tightening\_\allowbreak installed\_\allowbreak during\_\allowbreak an\_\allowbreak outage\_\allowbreak is\_\allowbreak in\_\allowbreak force\_\allowbreak on\_\allowbreak recovery},
\texttt{test\_\allowbreak the\_\allowbreak policy\_\allowbreak hash\_\allowbreak on\_\allowbreak every\_\allowbreak record\_\allowbreak names\_\allowbreak the\_\allowbreak version\_\allowbreak that\_\allowbreak decided}.
\end{enumerate}

In rows 2 and 4 a removal obtains less than every attempt. Without
narrowing at every hop, 220 of the 490 damaged chains are admitted, each one
a hop that widened its parent or lengthened the path, and the rest of the
damage is caught by checks the removal leaves in place. Without exception authority falling during an outage, the 385 remedies presented with their
own confirmation go through. The rail is itself a boundary. Rows 10 and 11
exist because an audit credential recognized before the decision would let
policy branch on it, and an audit verdict differing from a settling one
would make the certification of Section~\ref{subsec:results-certification}
a statement about a different system.

\section{Level Certification Procedure}
\label{supp:certification}
The five correctly configured deployments of
Section~\ref{subsec:results-certification} differ only in the policy
document and in the scope of the token issued. Each was presented with the
predicates Tables~\ref{tab:controls} and~\ref{tab:certify} assign to the level it claims, decided by issuing requests, reading the decision log, and causing
events on the rail that does not settle. The three misconfigured
deployments fail only the predicates naming the missed obligation,
\texttt{confirmation.required} together with its transaction-specific
companion at L3, \texttt{token.expiry\_finite} at L4, and
\texttt{remedy.witness\_exists} at L5, while the rest of each claim holds.
Demoting any of the three would have discarded which obligation was missed.
In the L5 case it would also have been wrong, since an L5 claim whose
enumeration covers every admissible remedy holds the L5 controls throughout
and fails only the predicate separating the two claims.

The witness check exercises Property~\ref{prop:l4l5}. Asked for a remedy that the policy admits and the
enumeration omits, the correctly configured L5 deployment produced a partial credit, and the widened one produced nothing. The injection checks run on the non-settling rail, and the procedure confirms that
no funds moved.

\section*{Acknowledgment}
The authors thank the Software Systems Team of the Chang Gung University
(CGU) Computer Center for their support of the LLM experiments.

\bibliographystyle{IEEEtran}
\bibliography{refs}

@article{wang2024,
  author  = {Wang, L. and Ma, C. and Feng, X. and Zhang, Z. and Yang, H. and Zhang, J. and Chen, Z. and Tang, J. and Chen, X. and Lin, Y. and Zhao, W. X. and Wei, Z. and Wen, J.},
  title   = {A Survey on Large Language Model Based Autonomous Agents},
  journal = {Frontiers of Computer Science},
  year    = {2024}
}

@inproceedings{yao2023,
  author    = {Yao, S. and Zhao, J. and Yu, D. and Du, N. and Shafran, I. and Narasimhan, K. and Cao, Y.},
  title     = {{ReAct}: Synergizing Reasoning and Acting in Language Models},
  booktitle = {Proc. of ICLR},
  year      = {2023}
}

@article{maes1999,
  author  = {Maes, P. and Guttman, R. H. and Moukas, A. G.},
  title   = {Agents That Buy and Sell},
  journal = {Communications of the ACM},
  year    = {1999}
}

@article{parasuraman2000,
  author  = {Parasuraman, R. and Sheridan, T. B. and Wickens, C. D.},
  title   = {A Model for Types and Levels of Human Interaction with Automation},
  journal = {IEEE Transactions on Systems, Man, and Cybernetics -- Part A: Systems and Humans},
  year    = {2000}
}

@misc{nist2023,
  author       = {{National Institute of Standards and Technology}},
  title        = {Artificial Intelligence Risk Management Framework ({AI RMF} 1.0)},
  howpublished = {NIST AI 100-1, National Institute of Standards and Technology},
  year         = {2023}
}

@misc{siu2026,
  author       = {Siu, V. and He, J. and Montgomery, K. and Wang, Z. and Gong, N. and Wang, C. and Song, D.},
  title        = {A Framework for Formalizing {LLM} Agent Security},
  howpublished = {arXiv:2603.19469 [cs.CR]},
  year         = {2026}
}

@misc{fido2026,
  author       = {{FIDO Alliance}},
  title        = {{FIDO Alliance} to Develop Standards for Trusted {AI} Agent Interactions},
  howpublished = {Announcement},
  year         = {2026}
}

@misc{ucp2026,
  author       = {{Google} and {Shopify}},
  title        = {{Universal Commerce Protocol}},
  howpublished = {\url{https://developers.googleblog.com/under-the-hood-universal-commerce-protocol-ucp/}},
  year         = {2026}
}

@misc{verifiableintent2026,
  author       = {{Mastercard}},
  title        = {{Verifiable Intent}: Open Specification for Cryptographic Agent Authorization in Commerce},
  howpublished = {\url{https://github.com/agent-intent/verifiable-intent}},
  year         = {2026}
}

@misc{zhang2026,
  author       = {Zhang, Y. and Xu, K.},
  title        = {Delegation Rights: Property, Agency, and Investment Incentives in the Age of {AI} Agents},
  howpublished = {arXiv:2606.31935 [econ.EM]},
  year         = {2026}
}

@misc{dora,
  author       = {{European Parliament and Council}},
  title        = {Regulation ({EU}) 2022/2554 on Digital Operational Resilience for the Financial Sector},
  howpublished = {Official Journal of the European Union, L 333},
  year         = {2022}
}

@misc{psd2,
  author       = {{European Parliament and Council}},
  title        = {Directive ({EU}) 2015/2366 on Payment Services in the Internal Market},
  howpublished = {Official Journal of the European Union, L 337},
  year         = {2015}
}

@misc{scarts,
  author       = {{European Commission}},
  title        = {Commission Delegated Regulation ({EU}) 2018/389 Supplementing Directive ({EU}) 2015/2366 with Regard to Regulatory Technical Standards for Strong Customer Authentication and Common and Secure Open Standards of Communication},
  howpublished = {Official Journal of the European Union, L 69},
  year         = {2018}
}

@misc{regulationE,
  author       = {{Consumer Financial Protection Bureau}},
  title        = {Electronic Fund Transfers ({Regulation E})},
  howpublished = {12 C.F.R. Part 1005},
  year         = {2024}
}

@article{fielding2002,
  author  = {Fielding, R. T. and Taylor, R. N.},
  title   = {Principled Design of the Modern {Web} Architecture},
  journal = {ACM Transactions on Internet Technology},
  year    = {2002}
}

@misc{nist800207,
  author       = {Rose, S. and Borchert, O. and Mitchell, S. and Connelly, S.},
  title        = {Zero Trust Architecture},
  howpublished = {NIST Special Publication 800-207, National Institute of Standards and Technology},
  year         = {2020}
}

@misc{xacml30,
  author       = {{OASIS}},
  title        = {{eXtensible Access Control Markup Language (XACML)} Version 3.0},
  howpublished = {OASIS Standard},
  year         = {2013}
}

@misc{mcp2026,
  author       = {{Anthropic}},
  title        = {{Model Context Protocol} Specification},
  howpublished = {\url{https://modelcontextprotocol.io/}},
  year         = {2026}
}

@misc{rfc6749,
  author       = {Hardt, D.},
  title        = {The {OAuth} 2.0 Authorization Framework},
  howpublished = {RFC 6749, Internet Engineering Task Force},
  year         = {2012}
}

@misc{rfc8693,
  author       = {Jones, M. and Nadalin, A. and Campbell, B. and Bradley, J. and Mortimore, C.},
  title        = {{OAuth} 2.0 Token Exchange},
  howpublished = {RFC 8693, Internet Engineering Task Force},
  year         = {2020}
}

@misc{rfc9396,
  author       = {Lodderstedt, T. and Richer, J. and Campbell, B.},
  title        = {{OAuth} 2.0 Rich Authorization Requests},
  howpublished = {RFC 9396, Internet Engineering Task Force},
  year         = {2023}
}

@misc{rfc9449,
  author       = {Fett, D. and Campbell, B. and Bradley, J. and Lodderstedt, T. and Jones, M. and Waite, D.},
  title        = {{OAuth} 2.0 Demonstrating Proof of Possession ({DPoP})},
  howpublished = {RFC 9449, Internet Engineering Task Force},
  year         = {2023}
}

@inproceedings{greshake2023,
  author    = {Greshake, K. and Abdelnabi, S. and Mishra, S. and Endres, C. and Holz, T. and Fritz, M.},
  title     = {Not What You've Signed Up For: Compromising Real-World {LLM}-Integrated Applications with Indirect Prompt Injection},
  booktitle = {Proc. of AISec},
  year      = {2023}
}

@misc{anthropicClaudeCode2026,
  author       = {{Anthropic}},
  title        = {{Claude Code} Overview},
  howpublished = {Claude Code Docs},
  year         = {2026}
}

@incollection{bradshaw2004,
  author    = {Bradshaw, J. M. and Feltovich, P. J. and Jung, H. and Kulkarni, S. and Taysom, W. and Uszok, A.},
  title     = {Dimensions of Adjustable Autonomy and Mixed-Initiative Interaction},
  booktitle = {Agents and Computational Autonomy},
  year      = {2004}
}

@incollection{bradshaw2005,
  author    = {Bradshaw, J. M. and Jung, H. and Kulkarni, S. and Johnson, M. and Feltovich, P. and Allen, J. and Bunch, L. and Chambers, N. and Galescu, L. and Jeffers, R. and Suri, N. and Taysom, W. and Uszok, A.},
  title     = {Toward Trustworthy Adjustable Autonomy in {KAoS}},
  booktitle = {Trusting Agents for Trusting Electronic Societies},
  year      = {2005}
}

@inproceedings{russell2006,
  author    = {Russell, N. and van der Aalst, W. M. P. and ter Hofstede, A. H. M.},
  title     = {Workflow Exception Patterns},
  booktitle = {Proc. of CAiSE},
  year      = {2006}
}

@inproceedings{adams2006,
  author    = {Adams, M. and ter Hofstede, A. H. M. and Edmond, D. and van der Aalst, W. M. P.},
  title     = {Worklets: A Service-Oriented Implementation of Dynamic Flexibility in Workflows},
  booktitle = {Proc. of OTM CoopIS},
  year      = {2006}
}

@article{ammari2019,
  author  = {Ammari, T. and Kaye, J. and Tsai, J. Y. and Bentley, F.},
  title   = {Music, Search, and {IoT}: How People (Really) Use Voice Assistants},
  journal = {ACM Transactions on Computer-Human Interaction},
  year    = {2019}
}

@misc{sec15c35,
  author       = {{U.S. Securities and Exchange Commission}},
  title        = {Risk Management Controls for Brokers or Dealers with Market Access},
  howpublished = {17 C.F.R. \S~240.15c3-5},
  year         = {2010}
}

@misc{progent2025,
  author       = {Shi, Tianneng and He, Jingxuan and Wang, Zhun and Li, Hongwei and Wu, Linyu and Guo, Wenbo and Song, Dawn},
  title        = {Progent: Securing {AI} Agents with Privilege Control},
  howpublished = {arXiv:2504.11703},
  year         = {2025}
}

@inproceedings{camel2025,
  author    = {Debenedetti, Edoardo and Shumailov, Ilia and Fan, Tianqi and Hayes, Jamie and Carlini, Nicholas and Fabian, Daniel and Kern, Christoph and Shi, Chongyang and Terzis, Andreas and Tram{\`e}r, Florian},
  title     = {Defeating Prompt Injections by Design},
  booktitle = {Proc. of IEEE SaTML},
  year      = {2026}
}

@inproceedings{agentspec2026,
  author    = {Wang, Haoyu and Poskitt, Christopher M. and Sun, Jun},
  title     = {{AgentSpec}: Customizable Runtime Enforcement for Safe and Reliable {LLM} Agents},
  booktitle = {Proc. of ICSE},
  year      = {2026}
}

@misc{rfc2693,
  author       = {Ellison, Carl and Frantz, Bill and Lampson, Butler and Rivest, Ron and Thomas, Brian and Ylonen, Tatu},
  title        = {{SPKI} Certificate Theory},
  howpublished = {RFC 2693, Internet Engineering Task Force},
  year         = {1999}
}

@misc{rfc5280,
  author       = {Cooper, David and Santesson, Stefan and Farrell, Stephen and Boeyen, Sharon and Housley, Russ and Polk, Tim},
  title        = {Internet {X.509} Public Key Infrastructure Certificate and Certificate Revocation List ({CRL}) Profile},
  howpublished = {RFC 5280, Internet Engineering Task Force},
  year         = {2008}
}

@inproceedings{macaroons2014,
  author    = {Birgisson, Arnar and Politz, Joe Gibbs and Erlingsson, {\'U}lfar and Taly, Ankur and Vrable, Michael and Lentczner, Mark},
  title     = {Macaroons: Cookies with Contextual Caveats for Decentralized Authorization in the Cloud},
  booktitle = {Proc. of NDSS},
  year      = {2014}
}

@misc{ucan2024,
  author       = {{UCAN Working Group}},
  title        = {{User-Controlled Authorization Network} ({UCAN}) Specification},
  howpublished = {\url{https://github.com/ucan-wg/spec}},
  year         = {2024}
}

@misc{unspsc,
  author       = {{GS1 US}},
  title        = {{United Nations Standard Products and Services Code} ({UNSPSC})},
  howpublished = {\url{https://www.unspsc.org}}
}

@misc{sok2025,
  author       = {Christodorescu, Mihai and Fernandes, Earlence and Hooda, Ashish and Jha, Somesh and Rehberger, Johann and Chaudhuri, Kamalika and Fu, Xiaohan and Shams, Khawaja and Amir, Guy and Choi, Jihye and Choudhary, Sarthak and Palumbo, Nils and Labunets, Andrey and Pandya, Nishit V.},
  title        = {Systems Security Foundations for Agentic Computing},
  howpublished = {arXiv:2512.01295},
  year         = {2025}
}

@misc{tomasev2026,
  author       = {Toma{\v{s}}ev, Nenad and Franklin, Matija and Osindero, Simon},
  title        = {Intelligent {AI} Delegation},
  howpublished = {arXiv:2602.11865},
  year         = {2026}
}

@inproceedings{arora2026,
  author    = {Arora, Chetan and Vogelsang, Andreas and Sharma, Abbi},
  title     = {Specifying the Delegated-Autonomy Boundary: Requirements Engineering for Agentic {AI}},
  booktitle = {Proc. of ASE},
  year      = {2026}
}

@inproceedings{chen2026,
  author    = {Chen, Yu-Sheng and Hou, Yoyo Tsung-Yu and Lin, Yu-Hsuan and Liu, Joshua Mu-En and Chen, WeiRong and Chen, Yihsiu},
  title     = {{AI} as the Phantom Limb: The Asymmetry of Attribution in Human vs. {AI} Delegation},
  booktitle = {Proc. of CHI},
  year      = {2026}
}

@inproceedings{uppala2026,
  author    = {Uppala, Rohith},
  title     = {Prompts Don't Protect: Architectural Enforcement via {MCP} Proxy for {LLM} Tool Access Control},
  booktitle = {Proc. of EMNLP (Industry Track)},
  year      = {2026}
}

@inproceedings{south2025,
  author    = {South, Tobin and Marro, Samuele and Hardjono, Thomas and Mahari, Robert and Whitney, Cedric Deslandes and Chan, Alan and Pentland, Alex},
  title     = {Position: {AI} Agents Need Authenticated Delegation},
  booktitle = {Proc. of ICML},
  year      = {2025}
}

@misc{acp2026,
  author       = {{OpenAI} and {Stripe}},
  title        = {{Agentic Commerce Protocol} ({ACP}), Version 2026-04-17},
  howpublished = {\url{https://github.com/agentic-commerce-protocol/agentic-commerce-protocol}},
  year         = {2026}
}

@misc{ukfinance2025,
  author       = {{UK Finance}},
  title        = {{Half Year Fraud Report 2025}},
  howpublished = {\url{https://www.ukfinance.org.uk/system/files/2025-10/Half%20Year%20Fraud%20Report%202025.pdf}},
  year         = {2025}
}

@misc{uksi2024,
  author       = {{HM Treasury}},
  title        = {The {Payment Services (Amendment) Regulations} 2024},
  howpublished = {Statutory Instrument 2024 No. 1013},
  year         = {2024}
}

@misc{mao2026sok,
  author       = {Mao, Qian'ang and Wang, Jiaxin and Liu, Ya and Zhu, Li and Ma, Cong and Yan, Jiaqi},
  title        = {{SoK}: Security of Autonomous {LLM} Agents in Agentic Commerce},
  howpublished = {arXiv:2604.15367},
  year         = {2026}
}

@misc{aviv2026ap2,
  author       = {Aviv, Avital and Gandh, Parth A. and Bitton, Ron and Shabtai, Asaf},
  title        = {Beyond the Mandate: A Systematic Security Analysis of the {Agent Payments Protocol} ({AP2})},
  howpublished = {arXiv:2608.23858},
  year         = {2026}
}

@misc{zhu2026runtime,
  author       = {Zhu, Genliang and Wang, Chu},
  title        = {Runtime Authorization for Resources Acquired by {AI} Agents},
  howpublished = {arXiv:2609.14744},
  year         = {2026}
}

@misc{ap2spec,
  author       = {{Google}},
  title        = {{Agent Payments Protocol} ({AP2}) Specification, Version 0.2},
  howpublished = {\url{https://github.com/google-agentic-commerce/AP2}},
  year         = {2026}
}

@misc{ietfchen2026,
  author       = {Chen, Meiling and Chen, Jia and Yao, Jiankang and Jiang, Yuning and Liu, Peter Chunchi and Liu, Xiang},
  title        = {Agent Authorization Use Cases and Gap Analysis},
  howpublished = {Internet-Draft draft-chen-oauth-agent-authz-use-cases-05, {IETF} {OAuth} Working Group, work in progress},
  year         = {2026}
}

@misc{w3c2026workshop,
  author       = {{W3C} and {GS1}},
  title        = {Report of the Workshop on E-Commerce for Humans and {AI} Agents, Zurich, 8--9 September 2026 (Draft)},
  howpublished = {\url{https://www.w3.org/2026/ecommerce-agents/report.html}},
  year         = {2026}
}

@misc{w3c2025wpsig,
  author       = {{W3C Web Payment Security Interest Group}},
  title        = {Minutes of the Meeting of 12 November 2025},
  howpublished = {\url{https://www.w3.org/2025/11/12-wpsig-minutes.html}},
  year         = {2025}
}

@inproceedings{pandey2026compose,
  author    = {Pandey, Anmol and Jain, Aditya and Chen, Liang and Maple, Carsten},
  title     = {Local Allow, Global Deny: Why Per-Action Authorization Does Not Compose in {LLM} Agents},
  booktitle = {Proc. of IEEE TPS-ISA},
  year      = {2026}
}

@misc{cao2026drift,
  author       = {Cao, Chuxue and Zeng, Jingru and Yin, Boqin and Zhou, Yujin and Huang, Yidan and Chen, Sujin and Yang, Jinluan and Li, Haoran and Guo, Yike and Han, Sirui},
  title        = {Authorization Drift in {LLM} Agents: Evaluating Boundary Compliance in Multi-Step Tool Use},
  howpublished = {arXiv:2611.09113},
  year         = {2026}
}

@misc{zhang2026authbench,
  author       = {Zhang, Zhiping and Li, Franklin Mingzhe and Huang, Zihao and Li, Tianshi},
  title        = {Act on Your Behalf, Beyond Your Authorization: Benchmarking {LLM} Agent Authorization Alignment},
  howpublished = {arXiv:2610.27548},
  year         = {2026}
}

@misc{yang2026approval,
  author       = {Yang, Xianglin and Zhang, Yechao and Liu, Jiahao and Chen, Yulin and Cao, Yuxin and Hooi, Bryan and Zhang, Jiaheng},
  title        = {From Approval to Abuse: Privilege Escalation Attacks on Harness-Protected Coding Agents},
  howpublished = {arXiv:2610.22987},
  year         = {2026}
}

@misc{breckenridge2026ihitl,
  author       = {Breckenridge, Samuel and Vilardell, Dani and Wang, Wenhao and Zhang, Fan and Juels, Ari},
  title        = {{I-HITL}: Inalienable Human-in-the-Loop},
  howpublished = {arXiv:2610.35835},
  year         = {2026}
}

@misc{toyoda2026guardscope,
  author       = {Toyoda, Kentaroh and Leung, Alex and U, Bhuvaneswari},
  title        = {guardscope: Measuring Which Actions Runtime Controls Check in {LLM} Agent Systems},
  howpublished = {arXiv:2611.15223},
  year         = {2026}
}

@misc{wang2026fallback,
  author       = {Wang, Liwen and Wu, Jiangrong and Li, Zongjie and Lyu, Zongyi and Wang, Shuai and Cheung, Shing-Chi},
  title        = {Recovery Gone Too Far: Understanding and Repairing Risky Fallback in {LLM} Agents},
  howpublished = {arXiv:2611.19886},
  year         = {2026}
}

@inproceedings{lee2026persistence,
  author    = {Lee, Seunghyun and Hwang, Jaehui and Han, Dongyoon and Yun, Sangdoo},
  title     = {``Don't Leave the Task Unfinished'': Persistence-Driven Violations under Quiet Oversight},
  booktitle = {NeurIPS Workshop BiAlign},
  year      = {2026}
}

@misc{nagarajan2026ledger,
  author       = {Nagarajan, Ashwin and Panesar, Gursimran and Yang, Alicia and Diab, Mona T. and Smith, Virginia and Muhamed, Aashiq},
  title        = {Write Once, Check Many: Reusable Ledgers for Post-Hoc Policy Compliance Auditing of Agent Trajectories},
  howpublished = {arXiv:2610.24483},
  year         = {2026}
}

@article{he2025survey,
  author  = {He, Feng and Zhu, Tianqing and Ye, Dayong and Liu, Bo and Zhou, Wanlei and Yu, Philip S.},
  title   = {The Emerged Security and Privacy of {LLM} Agent: A Survey with Case Studies},
  journal = {ACM Computing Surveys},
  year    = {2025}
}

@inproceedings{wang2026econ,
  author    = {Wang, Yutian and Wan, Sean and Wang, Xuechao and Chen, Shiping and Zhang, Luyao},
  title     = {{SoK}: The Economics of Trustworthy Agentic Commerce: Information, Incentives, and Interoperability across {Web2} and {Web3}},
  booktitle = {NeurIPS Workshop on Agentic Web},
  year      = {2026}
}

@inproceedings{zhan2025adaptive,
  author    = {Zhan, Qiusi and Fang, Richard and Panchal, Henil Shalin and Kang, Daniel},
  title     = {Adaptive Attacks Break Defenses Against Indirect Prompt Injection Attacks on {LLM} Agents},
  booktitle = {Findings of NAACL},
  year      = {2025}
}

@inproceedings{nasr2026attacker,
  author    = {Nasr, Milad and Carlini, Nicholas and Sitawarin, Chawin and Schulhoff, Sander V. and Hayes, Jamie and Ilie, Michael and Pluto, Juliette and Song, Shuang and Chaudhari, Harsh and Shumailov, Ilia and Thakurta, Abhradeep and Xiao, Kai Yuanqing and Terzis, Andreas and Tram{\`e}r, Florian},
  title     = {The Attacker Moves Second: Stronger Adaptive Attacks Bypass Defenses Against {LLM} Jailbreaks and Prompt Injections},
  booktitle = {Proc. of USENIX Security},
  year      = {2026}
}

\end{document}